\PassOptionsToPackage{dvipsnames}{xcolor}
\documentclass[vecphys]{SNmult}

\usepackage[T1]{fontenc}
\usepackage{type1cm}
\usepackage{graphicx}
\usepackage[bottom]{footmisc}
\usepackage{amsmath,amsfonts,amssymb}
\usepackage{newtxtext}
\usepackage{newtxmath}
\usepackage{multirow}
\usepackage{hyperref}
\usepackage{booktabs}       
\usepackage{amsmath,amssymb} 

\begin{document}

\title*{Quantum Error Correction for Reliable Quantum Memory}
\titlerunning{Quantum Error Correction}

\author{Younghun Kim, Muhammad Usman}
\authorrunning{Y. Kim and M. Usman}

\institute{Younghun Kim \at School of Physics, The University of Melbourne, Parkville, 3010, Victoria, Australia\\
Data61, CSIRO, Clayton, 3168, Victoria, Australia
\and Muhammad Usman \at Faculty of Information Technology, Monash University, Clayton, 3800, Victoria, Australia}

\maketitle

\abstract{Quantum error correction (QEC) bridges the gap between fragile physical qubits and long-lived logical qubits, providing a feasible framework for fault-tolerant quantum architectures. This chapter introduces the concepts and terminology needed to follow the modern QEC literature, including subsequent chapters. We draw parallels between classical and quantum coding, emphasizing the role of parity checks in detecting and correcting errors, and we focus on encoding and syndrome extraction as the ingredients of a robust quantum memory. Concrete examples such as the repetition code and Shor's nine-qubit code lead into the Knill-Laflamme correctability criterion, the stabilizer formalism, and the Calderbank-Shor-Steane construction that underpins practical codes such as surface and quantum low-density parity-check (qLDPC) codes. Hopefully, having established concepts of encoding and syndrome extraction in this chapter will lead readers to comprehensively understand the crucial parts of the classical decoding process to be detailed in subsequent chapters.
}

\section{Introduction}\label{sec:intro}
Large-scale, reliable quantum computation promises solutions to problems that are classically intractable in integer factorization~\cite{shor_polynomial-time_1997}, database search~\cite{grover_fast_1996}, chemistry~\cite{cao_quantum_2019,peruzzo_variational_nodate}, many-body physics~\cite{fauseweh_quantum_2024}, and cryptography~\cite{portmann_security_2022}. Realizing this potential depends on performing computations reliably with fragile quantum states. For decades, this requirement has driven the theoretical and experimental development of quantum error correction (QEC) as the foundation for fault-tolerant quantum computation (FTQC)~\cite{shor_scheme_1995,steane_error_1996,gottesman_stabilizer_1997,bombin_topological_2006,terhal_quantum_2015,litinski_game_2019,krinner_realizing_2022,google_quantum_ai_suppressing_2023,google_quantum_ai_and_collaborators_quantum_2025,rosenfeld_magic_2025}. This approach is fundamentally based on the threshold theorem~\cite{knill_resilient_1998}, which makes the goal precise, stating that if physical error rates are below a nonzero threshold, encoded quantum information can, in principle, be protected for arbitrarily long computations by increasing the error-correction overhead. Reaching the below-threshold regime on present-day hardware, however, requires QEC codes that are compatible with the connectivity and gate fidelities of quantum processors~\cite{divincenzo_physical_2000}. Designing logical memories that provide strong error protection while maintaining feasible hardware demands through relatively high threshold values is therefore essential for achieving scalable quantum computation~\cite{devoret_superconducting_2013}.

The current state of the art in QEC marks a significant transition from theoretical proposals to experimental demonstrations on hardware across multiple physical modalities. While early architectures were largely limited to demonstrations of error detection on a small scale, recent experiments on superconducting~\cite{krinner_realizing_2022,google_quantum_ai_suppressing_2023,google_quantum_ai_and_collaborators_quantum_2025}, neutral-atom~\cite{bluvstein_logical_2024,bluvstein_fault-tolerant_2026}, and trapped-ion~\cite{postler_demonstration_2022} platforms have demonstrated increasingly reliable QEC-based quantum memories. In particular, these experiments have achieved non-trivial error suppression through system scaling, with error-protected qubits outperforming the best-performing physical qubits in their respective hardware platforms. Among QEC codes, topological codes remain a promising near-term approach, particularly for superconducting processors, owing to their nearest-neighbor connectivity requirements and high error thresholds~\cite{kitaev_fault-tolerant_2003,dennis_topological_2002,fowler_surface_2012}. In parallel, neutral-atom and trapped-ion platforms, which offer relaxed connectivity constraints, have enabled the implementation of various QEC codes and demonstrated error-corrected operations beyond reliable quantum memory toward universal quantum computation~\cite{postler_demonstration_2022,bluvstein_logical_2024,bluvstein_fault-tolerant_2026}. In addition, the need to reduce the spacetime overhead of fault-tolerant computation further motivates the development of quantum low-density parity-check (qLDPC) codes~\cite{yoder_tour_2025,cain_shors_2026,webster_pinnacle_2026,tripier_fault-tolerant_2026}, which offer a more favorable physical qubit to error-corrected qubit ratio for computationally intensive quantum algorithms. Despite their different hardware requirements and code structures, these approaches share the goal of realizing a reliable quantum memory with the same conceptual idea~\cite{gottesman_stabilizer_1997,dennis_topological_2002}, providing the foundation for the concepts developed in this chapter.

Before diving into QEC itself, it is useful to briefly overview the approaches to dealing with noise.

\begin{itemize}
\item \textbf{Mitigate error effects: } Error mitigation characterizes the noise and uses classical post-processing to estimate noise-free expectation values~\cite{temme_error_2017,cai_quantum_2023}. It infers observables rather than states, and its sampling cost can grow rapidly with quantum circuit size, limiting its scalability.

\item \textbf{Suppress decoherence: } Unwanted decoherence can also be suppressed through scheduled gate sequences. \emph{Dynamical decoupling} achieves this by averaging out or suppressing unwanted interactions~\cite{viola_dynamical_1999}. These methods are relatively inexpensive and widely used, but primarily address decoherence and coherent errors rather than correcting faults that have already accumulated in a quantum state. In practice, they are often used in conjunction with error mitigation or QEC.

\item \textbf{Detect and correct errors: } The QEC approach encodes \emph{logical qubits} into a larger system of physical qubits, allowing errors to be detected from measurements and corrected using a classical decoder. In principle, QEC can achieve arbitrarily low logical error rates for arbitrarily long computations when physical error rates are below a threshold~\cite{knill_resilient_1998}, at the cost of a spacetime overhead that depends on the code and hardware architecture.
\end{itemize}

This chapter focuses on the conceptual foundations of this third strategy, with particular emphasis on repeated Pauli-product measurements that reveal information about errors without destroying the encoded quantum information. The resulting measurement outcomes, known as \emph{syndromes}, provide the information needed to identify and correct errors. These syndromes serve as the primary input to classical decoders, which are discussed in more detail in later chapters. This chapter therefore provides an introduction to the decoding problem by describing how syndromes are generated and establishing the concepts and terminology needed for the discussions that follow. We assume familiarity with Dirac notation, Pauli operators, unitary evolution, and projective measurements, and encourage readers to refer to standard textbooks for additional background as needed~\cite{nielsen_quantum_2010}. 

The chapter is organized as follows. First, in Section~\ref{sec:classical}, we introduce the redundancy required for error correction and the notation of error-correcting codes for both classical and quantum codes. In Section~\ref{sec:properties}, we then explain why classical error-correcting codes cannot be directly applied to the quantum world. In Section~\ref{sec:noise}, we characterize noise as a quantum noisy channel, with particular emphasis on Pauli errors. Subsequently, in Sections~\ref{sec:rep} and~\ref{sec:shor}, we construct the fine examples by covering the quantum repetition code and Shor's nine-qubit code, the first code capable of correcting an arbitrary single-qubit error. Section~\ref{sec:criterion} places these examples in the context of the Knill-Laflamme correctability criterion. Section~\ref{sec:stab} introduces the stabilizer formalism, which provides a general framework for constructing QEC codes, while Section~\ref{sec:syndrome} translates this formalism into syndrome extraction circuits for realizing an error-corrected qubit. In Section~\ref{sec:css}, we introduce the Calderbank-Shor-Steane (CSS) construction as a framework for constructing QEC code families, including toric, color, and qLDPC codes. Section~\ref{sec:graphics} visualizes these codes as unit cells on a torus, revisiting the examples through their graphical representations. Finally, Section~\ref{sec:conclusion} summarizes the main concepts developed in this chapter and introduces decoding as the essential final step to achieve reliable quantum memory.

\section{Classical Error Correction}\label{sec:classical}
The central idea of error correction is redundancy. Rather than storing information in a single physical component, the system distributes it across many components so that a few errors affecting some of them do not corrupt the logical information.

The classical three-bit repetition code provides a simple example. A logical bit, which stores the binary information, is encoded by copying a bit three times, like logical $0$ becomes $000$, while logical $1$ becomes $111$. If a single bit-flip error occurred in the middle, mapping $000$ to $010$, a majority vote that chooses the most frequent bit value in a string recovers the more frequent value and restores the state to $000$. The same construction can be extended to an $N$-bit repetition code, with logical $0$ mapped to a string of $N$ zeros and logical $1$ to a string of $N$ ones. Increasing $N$ makes the code more likely to recover the original logical bit through majority vote in the presence of multiple simultaneous bit-flip errors.

Code parameters are conventionally denoted by the $[n,k,d]$ notation; for quantum codes, double brackets, $[[n,k,d]]$, are used to distinguish them from classical codes, as introduced in Section~\ref{sec:shor}~\cite{calderbank_quantum_1998}. Here, $n$ is the number of physical components in the block, $k$ is the number of encoded logical computational bits (qubits), and $d$ is the \emph{code distance}: the minimum number of errors that transform one valid logical state into another, producing an undetectable logical failure~\cite{knill_theory_1997}.

The three-bit repetition code is therefore a $[3,1,3]$ code. One logical bit is encoded into three physical bits, and three bit flips are required to transform $000$ into $111$. The $N$-bit version is an $[N,1,N]$ code for the same reason. In essence, the code distance quantifies the redundancy achieved at the cost of using $n$ physical bits. Classical systems obtain this protection by copying physical bits.

A code of distance $d$ can detect up to $d-1$ errors and uniquely identify up to
\begin{equation}
t=\left\lfloor \frac{d-1}{2} \right\rfloor
\label{eq:t}
\end{equation}
errors. Beyond this point, the corrupted logical state can be at least as close to another logical state as it is to the original. Hence, $t$ is the maximum number of errors that the code can correct. This fundamental property also holds for QEC codes of distance $d$~\cite{knill_theory_1997}.

\section{Why Classical Codes Fail For Quantum Systems}\label{sec:properties}
Errors are not unique to quantum devices. Classical computing encountered them long before, and classical coding theory is mature~\cite{hamming_error_1950}. Unfortunately, adapting those concepts to the quantum setting is not straightforward because they conflict with basic quantum principles for the following reasons.

\begin{itemize}
    \item \textbf{No cloning: } While classical codes can freely copy bits, the no-cloning theorem forbids the map $\vert{}\psi\rangle\mapsto\vert{}\psi\rangle\otimes\vert{}\psi\rangle\otimes\vert{}\psi\rangle$ for an arbitrary unknown quantum state. Quantum redundancy must therefore be created in an alternative way rather than by simply duplicating the state~\cite{wootters_single_1982}.
    
    \item \textbf{Measurement collapses the state: } Classical bits can be read without affecting their state. In contrast, measuring a qubit projects its state and can destroy the superposition being protected. Hence, any useful measurement must reveal the presence of an error while learning nothing about the encoded logical information.
    
    \item \textbf{Continuous error forms: } A classical bit is susceptible to a bit flip, whereas a qubit can experience a continuum of unitary transformations, including arbitrarily small rotations. This leads to an infinite family of possible errors that cannot be listed and corrected one by one, so at first glance, QEC appears impossible.
    
\end{itemize}

These obstacles appear daunting, but the following sections resolve them one at a time. Specifically, we use entanglement to supply redundancy without cloning. Pauli product measurements (PPMs) allow us to extract error information without collapsing the logical state. Finally, these measurements can discretize continuous noise into a finite set of Pauli errors. With that in mind, let us first understand what we call errors in quantum information.

\section{Quantum Noise Channel}\label{sec:noise}

On a quantum device, errors are modeled as unintended operations acting on the qubit state. At the hardware level, they arise from several characteristic sources~\cite{miao_overcoming_2023,harper_crosstalk_2025,gicev_crosstalk_2026}. A common mathematical framework uses the density matrix $\rho$, which describes both pure and mixed states, to understand such noise~\cite{nielsen_quantum_2010}.

\begin{itemize}
    \item \textbf{Dephasing (decoherence): } A superposition evolves toward a classical mixture as the off-diagonal elements of $\rho$ decay.
    \item \textbf{Depolarization: } The qubit state is gradually mixed with the maximally mixed state.
    \item \textbf{Relaxation: } An excited state decays toward its ground state.
    \item \textbf{Erasure and leakage: } A qubit is physically lost, or it leaks from the computational subspace into a higher energy level.
    \item \textbf{Crosstalk: } Miscalibrated pulses and unwanted couplings between neighboring physical components can introduce correlated errors among locally interacting qubits, rather than independent faults.
\end{itemize}

Not all, but many, of these noise mechanisms can be described by a quantum error channel. The density matrix (quantum state) evolves under a completely positive trace-preserving (CPTP) map, written with Kraus operators $\{E_k\}$ as
\begin{equation}
\mathcal{E}(\rho) = \sum_k E_k \rho E_k^\dagger .
\end{equation}
When the Kraus operators correspond to distinct outcomes, the probability associated with $E_k$ is $\mathrm{Tr}(E_k \rho E_k^\dagger)$, which depends on $\rho$. The set $\{E_k\}$ is not unique because different collections can represent the same map, with a valid CPTP representation satisfying $\sum_k E_k^\dagger E_k = I$. Within this framework, the Pauli channel is particularly useful for QEC, since continuous single-qubit errors can be expressed as a linear combination of bit flips ($X$), phase flips ($Z$), and combined bit-phase flips ($Y$). 
\begin{equation}
\mathcal{E}(\rho) = \sum_{P_i \in \{I, X, Y, Z\}} p_i\, P_i \rho P_i .
\end{equation}
Three well-known Pauli error channels are as follows.

\begin{itemize}
    \item \textbf{Bit-flip error:} The channel contains only the Pauli $X$ operator, which exchanges
    $|0\rangle \leftrightarrow |1\rangle$. With error probability $p$,
    \begin{equation}
    \mathcal{E}_{BF}(\rho) = (1-p)\rho + p X \rho X,
    \end{equation}
    where the Kraus operators are $E_0 = \sqrt{1-p}\,I$ and $E_1 = \sqrt{p}\,X$.
    
    \item \textbf{Dephasing (phase-flip) error:} The channel contains only the Pauli $Z$ operator, which introduces a phase flip, $|1\rangle \rightarrow -|1\rangle$:
    \begin{equation}
    \mathcal{E}_{PF}(\rho) = (1-p)\rho + p Z \rho Z,
    \end{equation}
    with Kraus operators $E_0 = \sqrt{1-p}\,I$ and $E_1 = \sqrt{p}\,Z$.
    
    \item \textbf{Depolarizing error:} A symmetric Pauli error channel, in which no error occurs with probability $1-p$ or the qubit undergoes a Pauli $X$, $Y$, or $Z$ error with equal probability $p/3$:
    \begin{equation}
    \mathcal{E}_{Depol}(\rho) = (1-p)\rho + \frac{p}{3} \left( X \rho X + Y \rho Y + Z \rho Z \right),
    \end{equation}
    with Kraus operators $E_0 = \sqrt{1-p}\,I$, $E_1 = \sqrt{p/3}\,X$, $E_2 = \sqrt{p/3}\,Y$, and $E_3 = \sqrt{p/3}\,Z$.
\end{itemize}

It is important to note that any single-qubit operator can be expanded into a linear combination of Pauli operators. Furthermore, Section~\ref{sec:syndrome} shows that parity-check measurements project a general, continuous error onto one of the corresponding discrete error sectors. It is therefore sufficient to design QEC codes that correct $X$ and $Z$ errors. Correcting both automatically handles $Y=iXZ$. Therefore, we will particularly focus on Pauli errors over other general errors throughout this chapter.

For $n$ qubits with independent noise, each qubit undergoes its own local error channel and the global map is the tensor product

\begin{equation}
    \begin{aligned}
    \mathcal{E}(\rho_{tot})
    &= \Bigl(\textstyle\bigotimes_{k=1}^n \mathcal{E}_k\Bigr)\rho_{tot} \\
    &= \sum_{P_1}\sum_{P_2}\cdots\sum_{P_n}
    \Bigl(\prod_{k=1}^n p^k_{P_k}\Bigr)
    (P_1\otimes\cdots\otimes P_n)
    \rho_{tot}
    (P_1\otimes\cdots\otimes P_n).
    \end{aligned}
\end{equation}

where $\rho_{tot}$ is the $n$-qubit density matrix, $P_k \in \{I,X,Y,Z\}$ acts on the $k$-th qubit, and $p^k_{P_k}$ is the corresponding probability.

As an example, we will shortly revisit the three-qubit bit-flip channel $\bigotimes_{k=1}^3 \mathcal{E}_{BF}$ in Section~\ref{sec:rep}. It comprises eight Kraus operators, whose probabilities are listed in Table~\ref{tab:3qubit_bitflip_grouped}.

\begin{table}[htpb]
    \centering
    \caption{Possible bit-flip errors on a three-qubit system, categorized by their error weight (the number of simultaneous bit flips). With the same error rate for each qubit, errors within the same weight occur with equal probability.}
    \label{tab:3qubit_bitflip_grouped}
    \renewcommand{\arraystretch}{1.25}
    \begin{tabular}{||c|c|c||}
        \hline\hline
        \textbf{Probability} & \textbf{Operator} & \textbf{Bit-flip Error} \\
        \hline
        $(1-p)^3$ & $I \otimes I \otimes I$ & No error \\
        \hline
        \multirow{3}{*}{$p(1-p)^2$} & $X \otimes I \otimes I$ & 1st qubit \\
        & $I \otimes X \otimes I$ & 2nd qubit \\
        & $I \otimes I \otimes X$ & 3rd qubit \\
        \hline
        \multirow{3}{*}{$p^2(1-p)$} & $X \otimes X \otimes I$ & 1st and 2nd qubits \\
        & $X \otimes I \otimes X$ & 1st and 3rd qubits \\
        & $I \otimes X \otimes X$ & 2nd and 3rd qubits \\
        \hline
        $p^3$ & $X \otimes X \otimes X$ & all qubits \\
        \hline\hline
    \end{tabular}
\end{table}

The probability of experiencing at least one $X$ error is $1-(1-p)^3$. For an $n$-qubit error channel, this generalizes to $1-(1-p)^n$, a probability that grows with $n$ for $0<p<1$. Adding qubits therefore makes physical faults more likely, not less. However, a QEC code restores the balance by correcting up to $t$ errors, as given in Eq.~\eqref{eq:t}. Because a logical failure then requires more than $t$ faults, the logical error rate scales as $\mathcal{O}(p^{t+1})$ for sufficiently small $p$. Eventually, for sufficiently small $p$, the final error rate can decrease exponentially with $t$. In the following section, we illustrate this error-correcting mechanism with the same bit-flip channel.

\section{Quantum Repetition Code}\label{sec:rep}

The quantum repetition code is arguably one of the simplest QEC codes, and it adapts the classical intuition from Section~\ref{sec:classical}~\cite{wootton_repetition_2018,google_quantum_ai_exponential_2021,kim_effectiveness_2025}. While it does not fully protect against arbitrary quantum noise, it successfully corrects a single error type (bit-flip errors). It therefore serves as an excellent vehicle for introducing the core concepts of detecting and correcting errors in the quantum regime.

The main discrepancy between the quantum and classical versions lies in how they introduce redundancy to expand the logical state basis. Copying a classical bit is trivial, but duplicating an unknown quantum state is strictly forbidden by the no-cloning theorem, as we discussed in Section~\ref{sec:properties}. Instead of using simple duplication, redundancy is introduced by entangling the data with \emph{ancilla qubits}, additional qubits prepared in a known state (here $\vert0\rangle$) that carry no information of their own, so that the logical basis states are extended across multiple qubits,

\begin{alignat}{2}
    \text{Classical mapping:} \quad 0 &\mapsto 000, \quad & 1 &\mapsto 111, \\ 
    \text{Quantum mapping:} \quad |0\rangle &\mapsto |000\rangle, \quad & |1\rangle &\mapsto |111\rangle .
\end{alignat}

Defining the logical basis states as $\vert{}0\rangle_L = \vert{}0_1 0_2 0_3\rangle$ and $\vert{}1\rangle_L = \vert{}1_1 1_2 1_3\rangle$, an arbitrary single-qubit state $\vert{}\psi\rangle = \alpha\vert{}0\rangle + \beta\vert{}1\rangle$ is encoded as the following logical state

\begin{equation}
|\psi\rangle_L = \alpha|0_1 0_2 0_3\rangle + \beta|1_1 1_2 1_3\rangle,
\end{equation}

\noindent with subscripts labeling physical qubits. 

Individual measurements of the data qubits would immediately collapse the superposition, which was the obstacle covered in Section~\ref{sec:properties}. The qubits therefore play distinct roles in addressing the issue. We use two types of qubits, \emph{data qubits} and \emph{syndrome qubits}: data qubits store the encoded state, while syndrome qubits are used to extract error parities without revealing the logical state. Section~\ref{sec:syndrome} develops the circuits in detail. Here we provide an overview of the role of the syndrome qubits in extracting the error information.

\begin{figure}[htp]
    \centering
    \begin{tabular}{@{}c@{\hspace{0.6em}}c@{}}
        \includegraphics[width=0.475\textwidth]{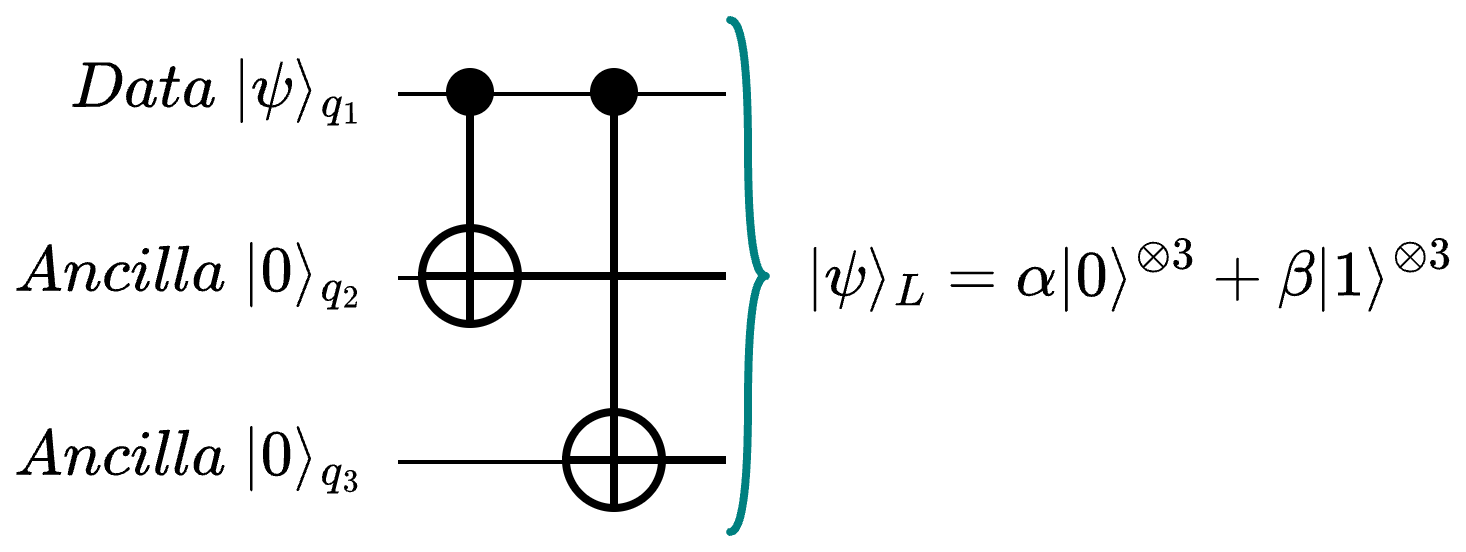} &
        \includegraphics[width=0.475\textwidth]{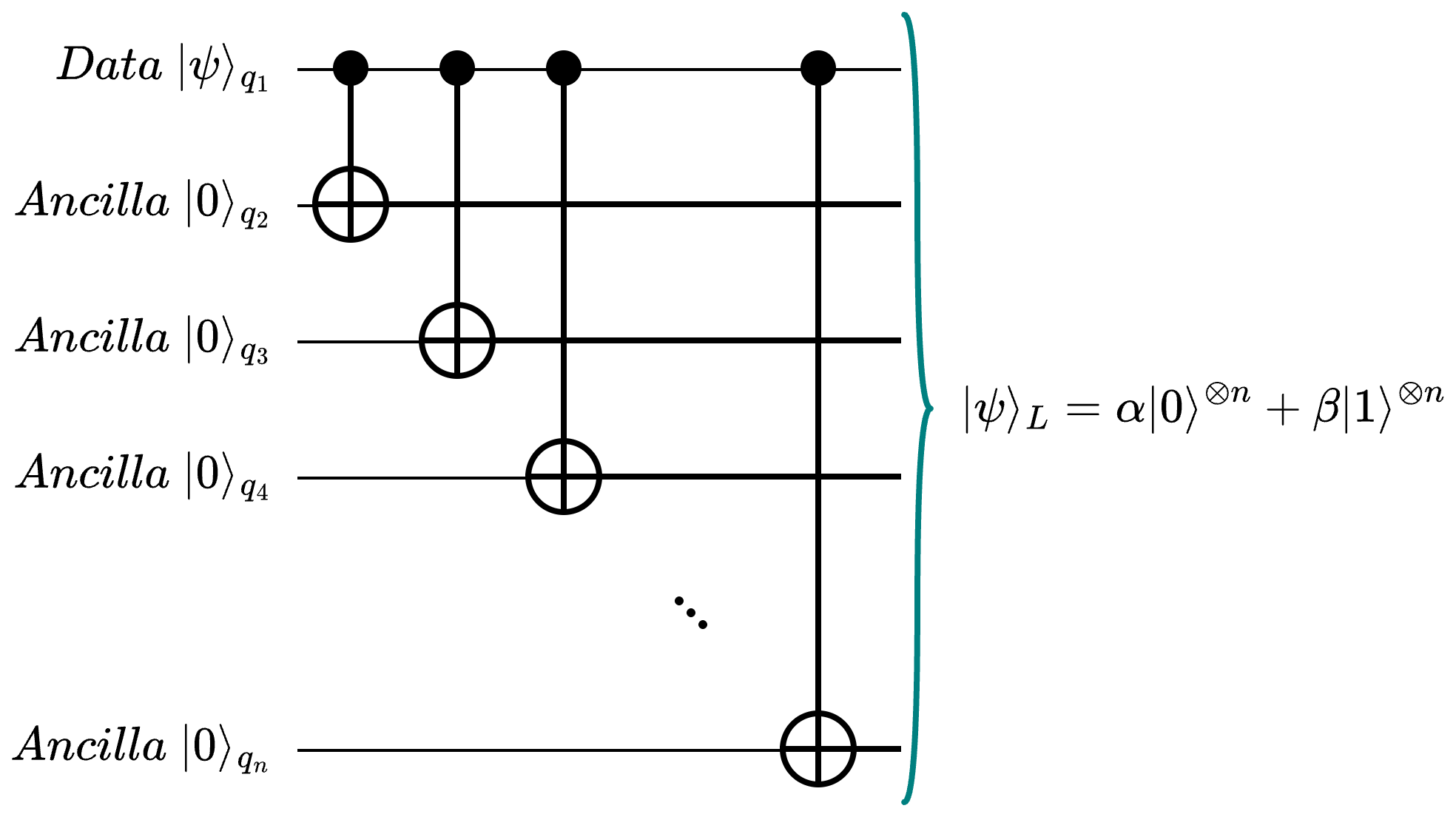} \\[0.35em]
        (a) & (b)
    \end{tabular}
    \caption{Encoding circuits for the quantum bit-flip code. (a)~Two CNOTs copy the computational-basis value of $|\psi\rangle=\alpha|0\rangle+\beta|1\rangle$ onto two ancillas, producing $|\psi\rangle_L=\alpha|000\rangle+\beta|111\rangle$. (b)~The same encoder with $n-1$ CNOTs produces $|\psi\rangle_L=\alpha|0\rangle^{\otimes n}+\beta|1\rangle^{\otimes n}$.}
    \label{fig:rep_enc}
\end{figure}

We will first look at how to prepare a logical qubit state using data qubits. The circuit shown in Fig.~\ref{fig:rep_enc} (a) prepares the logical state using a single data qubit $\vert\psi\rangle$ and two ancilla qubits initialized in $\vert0\rangle$, applying a CNOT gate from the data qubit ($q_1$) to each ancilla. Note that the data qubit acts as the control for all operations, while the ancillas serve as the targets. The circuit can be generalized to the $n$-qubit repetition code, which requires $n-1$ CNOT gates, as illustrated in Fig.~\ref{fig:rep_enc} (b). Hence, it performs the mapping

\begin{equation}
    \vert{}\psi\rangle \otimes \vert{}0\rangle^{\otimes (n-1)}
    \mapsto
    \alpha\vert{}0\rangle^{\otimes n} + \beta\vert{}1\rangle^{\otimes n}.
    \end{equation}

Once the logical state is prepared, the system should monitor for errors without collapsing the encoded state. In the three-qubit repetition code, the measurement outcomes of the syndrome qubits return a binary string, known as a \emph{syndrome}. The syndrome is determined by the eigenvalues of the nearest-neighbor checks $Z_i Z_{i+1}$ for $i\in\{1,2\}$, which act exclusively on the data qubits and are known as \emph{parity checks}. By mapping the eigenvalues $+1$ and $-1$ to the classical bits $0$ and $1$, respectively, a bit flip $X_2$ produces the syndrome $11$ on the corrupted state $\alpha\vert{}0_1 1_2 0_3\rangle + \beta\vert{}1_1 0_2 1_3\rangle$. Applying the same rule to every single-qubit $X$ error yields Table~\ref{tab:syndrome}.

\begin{table}[htpb]
    \centering
    \caption{Possible syndromes for the three-qubit repetition code subject to a single bit-flip error. Each syndrome bit records the eigenvalue of a nearest-neighbor parity check, mapping $+1$ to $0$ and $-1$ to $1$, respectively.}
    \label{tab:syndrome}
    \renewcommand{\arraystretch}{1.25}
    \resizebox{\linewidth}{!}{%
    \begin{tabular}{||c|c|c|c|c||}
        \hline\hline
        \multirow{2}{*}{\textbf{Error}} & \multirow{2}{*}{\textbf{Corrupted Logical State}} & \textbf{$Z_1Z_2$} & \textbf{$Z_2Z_3$} & \multirow{2}{*}{\textbf{Syndrome}} \\
        & & \textbf{Eigenvalue} & \textbf{Eigenvalue} & \\
        \hline
        No Error ($I$) & $\alpha|0_10_20_3\rangle + \beta|1_11_21_3\rangle$ & $+1$ & $+1$ & 00 \\
        $X_1$ & $\alpha|1_10_20_3\rangle + \beta|0_11_21_3\rangle$ & $-1$ & $+1$ & 10 \\
        $X_2$ & $\alpha|0_11_20_3\rangle + \beta|1_10_21_3\rangle$ & $-1$ & $-1$ & 11 \\
        $X_3$ & $\alpha|0_10_21_3\rangle + \beta|1_11_20_3\rangle$ & $+1$ & $-1$ & 01 \\
        \hline\hline
    \end{tabular}%
    }
\end{table}

Because each bit-flip error produces a distinct non-zero syndrome, we can uniquely identify the corrupted qubit and correct it by applying a subsequent $X$ operation, since $X^2=I$. Importantly, the encoded quantum information survives this process because the measurements only extract the relative parity between neighboring data qubits, revealing the error information without collapsing the logical state. While this mechanism effectively protects against bit-flip errors and can be generalized naturally to $n$ qubits, it offers no protection against phase ($Z$) errors. On the other hand, by applying a transversal Hadamard gate to every data qubit, we exchange the $Z$ and $X$ bases, producing a dual code that protects against phase flips instead. However, neither the repetition code nor its dual code can independently correct an arbitrary single-qubit error. To address this issue, we concatenate them, as demonstrated in the following section, which yields Shor's code, a quantum error-correcting code capable of correcting arbitrary single-qubit errors.

\section{The First QEC Code (Shor's code)}\label{sec:shor}

The three-qubit repetition code protects against a single bit-flip error but is still vulnerable to uncorrected phase-flip errors. Specifically, a $Z$ error on any data qubit maps $\alpha\vert{}000\rangle+\beta\vert{}111\rangle$ to $\alpha\vert{}000\rangle-\beta\vert{}111\rangle$, which is a logical phase flip on the encoded state. Because $Z$ errors commute with the parity checks we discussed in Section~\ref{sec:rep}, they produce the trivial syndrome ($00$) and remain undetectable. Furthermore, attempting to alter the parity checks to detect these phase errors directly would extract the logical information, thereby collapsing the encoded state.

This limitation does not imply that phase errors are uncorrectable; rather, it motivates the construction of a dual code. Because the Hadamard gate exchanges the Pauli $X$ and $Z$ operators via $HXH=Z$ and $HZH=X$, applying a transversal Hadamard operation to every data qubit of the repetition code transforms it into its dual code. The dual code has logical states defined in the $X$ basis instead of the $Z$ basis, allowing it to correct phase-flip errors while remaining vulnerable to bit-flip errors. Specifically, the logical basis states are defined in the $X$ basis as
\begin{equation}
|0\rangle_L = |+\rangle^{\otimes3},\qquad |1\rangle_L = |-\rangle^{\otimes3},
\end{equation}
Consequently, an arbitrary quantum state $\vert{}\psi\rangle = \alpha\vert{}0\rangle + \beta\vert{}1\rangle$ should be encoded as
\begin{equation}
|\psi\rangle_L = \alpha|+\rangle^{\otimes3} + \beta|-\rangle^{\otimes3}.
\end{equation}
The parity checks become nearest-neighbor $X$ operators $X_iX_{i+1}$ for $i\in\{1,2\}$ instead, and a single $Z$ error flips the syndrome bits exactly as an $X$ error did for $Z_iZ_{i+1}$. The dual code is, however, vulnerable again to bit-flip errors. 

Given that the repetition and dual codes independently correct $X$ and $Z$ errors, it is important to ask whether their properties can be combined to correct both simultaneously. Shor's nine-qubit code protects against both types of errors by concatenating the dual code with the repetition code, where a logical state of one encoding becomes the input to the next~\cite{shor_scheme_1995,nguyen_demonstration_2021}. The data qubit is first encoded in the three-qubit dual code, $\vert0\rangle\mapsto\vert{+}{+}{+}\rangle$ and $\vert1\rangle\mapsto\vert{-}{-}{-}\rangle$, which protects against phase-flip errors. Each of those three qubits is then encoded in a three-qubit repetition code, $\vert\pm\rangle\mapsto(\vert000\rangle\pm\vert111\rangle)/\sqrt{2}$, to correct bit-flip errors. The resulting logical states are defined as 
\begin{align}
|0\rangle_L &= \frac{1}{2\sqrt{2}}
\bigl(|0_10_20_3\rangle+|1_11_21_3\rangle\bigr)
\otimes
\bigl(|0_40_50_6\rangle+|1_41_51_6\rangle\bigr)
\otimes
\bigl(|0_70_80_9\rangle+|1_71_81_9\rangle\bigr), \label{eq:shor0} \\
|1\rangle_L &= \frac{1}{2\sqrt{2}}
\bigl(|0_10_20_3\rangle-|1_11_21_3\rangle\bigr)
\otimes
\bigl(|0_40_50_6\rangle-|1_41_51_6\rangle\bigr)
\otimes
\bigl(|0_70_80_9\rangle-|1_71_81_9\rangle\bigr), \label{eq:shor1}
\end{align}
and an arbitrary logical state is $|\psi\rangle_L = \alpha|0\rangle_L + \beta|1\rangle_L$. To construct this, the nine physical data qubits are partitioned into three distinct blocks, $(1,2,3)$, $(4,5,6)$, and $(7,8,9)$. Each of these blocks acts as an independent three-qubit repetition code. Parity checks and corrections for $X$ and $Z$ errors can proceed separately, reusing the syndrome measurement concepts from Section~\ref{sec:rep}.

\begin{itemize}
    \item \textbf{Correcting bit-flip errors: }
    Within each block, one measures the two nearest-neighbor $Z$ checks of the three-qubit repetition code: $Z_1Z_2$ and $Z_2Z_3$ in the first block, and likewise $Z_4Z_5$, $Z_5Z_6$, $Z_7Z_8$, and $Z_8Z_9$ in the others. A single $X$ error flips only the syndrome bits associated with its own block. The six $Z$-type syndrome bits can identify both the block and the corrupted qubit. Once the error is identified, we apply an $X$ gate to correct the error and restore the state.

    \item \textbf{Correcting phase-flip errors: }
    A single $Z$ error on any data qubit within a block flips the relative phase between $\vert{}000\rangle$ and $\vert{}111\rangle$. We can identify the corrupted block by comparing the three blocks pairwise with the weight-six $X$ checks
    \begin{equation}
    X_1X_2X_3X_4X_5X_6
    \quad\text{and}\quad
    X_4X_5X_6X_7X_8X_9.
    \end{equation}
    The two syndrome bits obtained from these $X$-type parity checks identify the faulty block, analogously to the dual code. Applying a single $Z$ gate to any qubit within that corrupted block corrects the phase-flip error. Importantly, these checks never reveal the logical state and do not disturb it. 
\end{itemize}

These eight parity checks, six $Z$-type and two $X$-type, all have $+1$ eigenvalues in both the logical states $\vert{}0\rangle_L$ and $\vert{}1\rangle_L$, so the trivial syndrome is all $0$s. Measuring their eigenvalues yields a syndrome that reports errors, and they are sufficient to correct any single-qubit error. However, it is important to note that a phase-flip error within one block, such as $Z_1$ or $Z_2$, shares the same syndrome. That ambiguity is not an issue because their product $Z_1Z_2$ acts as the identity on every logical state, so the two errors are equivalent on the code space, and either correction succeeds. A simultaneous bit and phase flip is a Pauli $Y$ error, so applying both corrections in sequence also corrects any single-qubit $Y$ error. Shor's code is thus the first example showing that any single-qubit Pauli error is correctable in principle.

Examples of the syndromes generated by single-qubit $X$ errors are provided in Table~\ref{tab:shor_x_syndromes}. To detect phase ($Z$) errors, the code employs two $X$-type parity checks that compare the relative signs between adjacent blocks. The corresponding syndromes for single-qubit $Z$ errors for these checks are detailed in Table~\ref{tab:shor_z_syndromes}.

\begin{table}[htpb]
    \centering
    \begin{minipage}[t]{0.48\textwidth}
        \centering
        \caption{$Z$-type Syndrome outcomes for a single bit-flip ($X$) error in Shor's nine-qubit code. For a given error, only the two $Z$-checks of the affected block can yield a $1$ outcome, while the remaining four checks evaluate to $0$. The checks for the first block $(Z_1Z_2,Z_2Z_3)$ are highlighted in \textcolor{BrickRed}{red}, the second block $(Z_4Z_5,Z_5Z_6)$ in \textcolor{ForestGreen}{green}, and the third block $(Z_7Z_8,Z_8Z_9)$ in \textcolor{NavyBlue}{blue}.}
        \label{tab:shor_x_syndromes}
        \renewcommand{\arraystretch}{1.25}
        \begin{tabular}{||c|c||}
            \hline\hline
            \textbf{Error} & \textbf{Syndrome} \\
            \hline
            No error ($I$) & \textcolor{BrickRed}{00}\textcolor{ForestGreen}{00}\textcolor{NavyBlue}{00} \\
            $X_1$ & \textcolor{BrickRed}{10}\textcolor{ForestGreen}{00}\textcolor{NavyBlue}{00} \\
            $X_2$ & \textcolor{BrickRed}{11}\textcolor{ForestGreen}{00}\textcolor{NavyBlue}{00} \\
            $X_3$ & \textcolor{BrickRed}{01}\textcolor{ForestGreen}{00}\textcolor{NavyBlue}{00} \\
            $X_5$ & \textcolor{BrickRed}{00}\textcolor{ForestGreen}{11}\textcolor{NavyBlue}{00} \\
            $X_9$ & \textcolor{BrickRed}{00}\textcolor{ForestGreen}{00}\textcolor{NavyBlue}{01} \\
            \hline\hline
        \end{tabular}
    \end{minipage}\hfill 
    \begin{minipage}[t]{0.48\textwidth}
        \centering
        \caption{$X$-type Syndrome with a single phase-flip ($Z$) error in Shor's nine-qubit code. These syndromes are determined by the two $X$-type parity checks $X_1X_2X_3X_4X_5X_6$ and $X_4X_5X_6X_7X_8X_9$. Because these checks evaluate parity at the block level rather than the individual qubit level, any single-qubit $Z$ error occurring within the same block produces the exact same syndrome outcome.}
        \label{tab:shor_z_syndromes}
        \renewcommand{\arraystretch}{1.25}
        \begin{tabular}{||c|c||}
            \hline\hline
            \textbf{Error} & \textbf{Syndrome ($s_1s_2$)} \\
            \hline
            No error ($I$) & 00 \\
            $Z_1$ & 10 \\
            $Z_2$ & 10 \\
            $Z_4$ & 11 \\
            $Z_5$ & 11 \\
            $Z_7$ & 01 \\
            $Z_9$ & 01 \\
            \hline\hline
        \end{tabular}
    \end{minipage}
\end{table}

Any nontrivial logical operator of Shor's code acts on at least three physical qubits, such as $\overline{X}=Z_1Z_4Z_7$ or $\overline{Z}=X_1X_2X_3$. The code distance is therefore $d=3$, which is the minimum weight of an undetectable error, we will discuss more details in Section~\ref{sec:stab}. In the standard QEC notation detailed in Section~\ref{sec:classical}, the code is denoted as a $[[9,1,3]]$ code, implying nine physical qubits ($n=9$) encode one logical qubit ($k=1$) and correct any single-qubit Pauli error, matching $t=1$ from Eq.~\eqref{eq:t}.

Shor's code resolves the problem left open by the repetition code alone, simultaneously protecting against both bit- and phase-flip errors. The core idea is concatenating an encoding for $X$ errors with its dual for $Z$ errors. Importantly, the arbitrary logical state is neither cloned nor measured directly; instead, the code employs entanglement to introduce redundancy. In the next section, we will look at a general correctability criterion in such QEC codes. Building on this fine example of single-qubit error correction, the next section expands our scope to establish the criteria for correctability in any quantum error-correcting code.

\section{QEC Conditions}\label{sec:criterion}
The examples in the previous sections show how QEC codes correct particular errors via a syndrome. They still leave an open question: given an encoding and a set of errors, when can a correction be performed? To answer that question, the Knill-Laflamme criterion provides necessary and sufficient conditions~\cite{knill_theory_1997}.

\subsection*{Encoding And Decoding Channel}

An encoding map $V = |0\rangle_L\langle 0| + |1\rangle_L\langle 1|$ embeds the original single-qubit space into an $n$-qubit space. The code space $\mathcal{C}$ is the set of valid encoded logical states, with projector

\begin{equation}
    \Pi = V V^\dagger .
\end{equation}

As detailed in Section~\ref{sec:noise}, a noise channel is specified by its Kraus operators $\{E_k\}$. Determining the correctability of a given noise channel amounts to asking whether the code can correct every error in the error subspace $\mathrm{Err}=\mathrm{span}\{E_k\}$. Specifically, a code corrects every error in $\mathrm{Err}$ if there exists a decoding channel $\mathcal{D}$ such that

\begin{equation}
    \mathcal{D} \circ \mathcal{E} \circ \mathcal{V} (\rho) = \mathcal{V} (\rho) ,
\end{equation}

where $\mathcal{V}(\cdot)=V(\cdot)V^\dagger$ is the encoding channel, $\mathcal{E}(\cdot)=\sum_k E_k(\cdot)E_k^\dagger$ is the noise channel discussed in Section~\ref{sec:noise}. That is, the combined operation of noise and decoding acts as the identity map on the encoded logical subspace. 

\subsection*{Knill-Laflamme Conditions}
An encoding with projector $\Pi$ corrects $\mathrm{Err}=\mathrm{span}\{E_k\}$ if and only if, for every pair $k,k'$, there exists a complex number $c_{kk'}$ such that

\begin{equation}
    \Pi E_{k'}^\dagger E_k^{} \Pi = c_{kk'}\,\Pi .
    \label{eq:KL}
    \end{equation}
    Equivalently, for orthonormal codewords $\vert{}\psi_i\rangle,\vert{}\psi_j\rangle$ spanning $\mathcal{C}$,
    \begin{equation}
    \langle\psi_j|E_{k'}^\dagger E^{}_k|\psi_i\rangle = \delta_{ij}\,c_{kk'} .
\end{equation}

There are two key requirements in the condition. 
\begin{itemize}
    \item \textbf{Distinguishability ($i\neq j$): } Corrupted states $E_k\vert{}\psi_i\rangle$ and $E_{k'}\vert{}\psi_j\rangle$ from different logical states must remain orthogonal. Otherwise, no measurement, that is, no parity check, can decide whether $E_k$ acted on $\vert{}\psi_i\rangle$ or $E_{k'}$ on $\vert{}\psi_j\rangle$. Typically, correctable errors map the logical subspace into mutually orthogonal subspaces.
    \item \textbf{No information leakage ($i=j$): } The overlap must equal a constant $c_{kk'}$ that depends only on the pair of errors, not on the logical state. If the overlap depended on the logical state, syndrome measurement would leak logical information and destroy the encoded superposition.
\end{itemize}

In short, the key requirements for correctability are 1. different logical states must remain orthogonal after the errors, and 2. the syndrome must never reveal the logical information.

Normally, a failure happens when two errors $E_k$ and $E_{k'}$ share the same syndrome and $E_{k'}^\dagger E_k$ is a nontrivial logical operator. No recovery map can then correct both errors, so the decoder may apply the recovery for $E_k$ when $E_{k'}$ has occurred, implementing an unintended logical operation. Then $\langle\psi_i\vert E_{k'}^\dagger E_{k}^{} \vert\psi_j\rangle$ can be nonzero for $i\neq j$, and the Knill-Laflamme conditions are violated. 

\section{Stabilizer Formalism}\label{sec:stab}
The parity checks of the repetition and Shor's code share a common structure, where they have multi-qubit Pauli operators, called \emph{stabilizers}, whose simultaneous $+1$ eigenspace defines the code space~\cite{gottesman_stabilizer_1997}. Hence, errors can be diagnosed by tracking which stabilizer eigenvalues are flipped to $-1$. Now, we will cover the \emph{stabilizer formalism} in the $n$-qubit Pauli group. Instead of writing each codeword, or logical state, as a $2^n$-dimensional superposition, one specifies the code space in terms of commuting stabilizers. Many QEC codes in current use, including the surface and bivariate bicycle codes discussed in Section~\ref{sec:css}, can be described naturally using this formalism~\cite{google_quantum_ai_and_collaborators_quantum_2025,yoder_tour_2025}.

\subsection*{Pauli Group}
The single-qubit Paulis are $\{I,X,Y,Z\}$ with $Y=iXZ$. On $n$ qubits, the \emph{Pauli group} $\mathcal{P}_n$ consists of all $n$-fold tensor products together with a phase in $\{+1,-1,+i,-i\}$ as follows,

\begin{equation}
    \mathcal{P}_n = \bigl\{\, i^\ell\, P_1\otimes P_2\otimes\cdots\otimes P_n \;\big|\; \ell\in\{0,1,2,3\},\; P_j\in\{I,X,Y,Z\}\,\bigr\}.
\end{equation}

The \emph{weight} of a Pauli string $P=P_1\otimes P_2 \otimes \cdots \otimes P_n$ is the number of non-identity operators. For a parity check, its weight counts the number of data qubits involved in the check. 

\subsection*{Stabilizers}
A \emph{stabilizer group} $\mathcal{S}$ is an Abelian subgroup of $\mathcal{P}_n$ that excludes $-I$. Because the group is Abelian, every element commutes with every other, guaranteeing a common $+1$ eigenspace that can be used as the code space ($\mathcal{C(S)}$), 

\begin{equation}
    \mathcal{C}(\mathcal{S})
    =
    \bigl\{\,|\psi\rangle\in(\mathbb{C}^2)^{\otimes n}
    \;\big|\;
    S|\psi\rangle=|\psi\rangle\;\;\forall\, S\in\mathcal{S}\,\bigr\}.
\end{equation}

In practice, one specifies $\mathcal{S}$ by a set of independent stabilizer generators ($S_i$),

\begin{equation}
    \mathcal{S}=\langle S_1,\ldots,S_{n-k}\rangle,
\end{equation}

where independence means that no generator is a product of the others. For an $[[n,k,d]]$ code, there must be $n-k$ independent generators. The resulting code space is therefore $2^k$-dimensional and encodes $k$ logical qubits in $n$ physical qubits. In practice, these generators act as the parity-check operators measured during syndrome extraction, with a $+1$ eigenvalue across all generators confirming that the state lies within the code space. A computational basis for the logical states can be obtained by projecting onto the code space and onto the $+1$ eigenspace of the logical operator $Z_L$,

\begin{equation}
    \begin{aligned}
    |0\rangle_L &\propto \frac{I+Z_L}{2}\prod_{i=1}^{n-k} \left( \frac{I+S_i}{2} \right) |0\rangle^{\otimes n} , \\
    |1\rangle_L &= X_L|0\rangle_L ,
    \end{aligned}
    \label{eq:log_state}
\end{equation}

\noindent where $X_L$ and $Z_L$ are the logical bit-flip and phase-flip operators, which act on the encoded qubit and are defined formally in the discussion of logical operators and distance later in this section. The projector $(I+Z_L)/2$ fixes which codeword is obtained. When $Z_L$ consists only of $Z$ operators, as in the repetition and Steane codes, $|0\rangle^{\otimes n}$ is already a $+1$ eigenstate of $Z_L$ and the projector has no effect. For Shor's code, where $Z_L=X_1X_2X_3$, however, the stabilizer projectors alone would give $(|0\rangle_L+|1\rangle_L)/\sqrt{2}$. 

The three-qubit bit-flip code of Section~\ref{sec:rep} is one such example, where the stabilizer group is generated by the two Pauli checks,

\begin{equation}
\mathcal{S}=\langle Z_1Z_2, Z_2Z_3\rangle,
\end{equation}

\noindent with code space spanned by $\vert{}0\rangle_L=\vert{}000\rangle$ and $\vert{}1\rangle_L=\vert{}111\rangle$.
Additionally, Shor's nine-qubit code uses the eight generators of Table~\ref{tab:shor_stabilizer}, six of $Z$-type and two of $X$-type. The logical states in Eqs.~\eqref{eq:shor0} and~\eqref{eq:shor1} are simultaneous $+1$ eigenstates of all eight operators, so they span $\mathcal{C}(\mathcal{S})$.

\begin{table}[htpb]
    \centering
    \caption{The stabilizer generators of Shor's $[[9,1,3]]$ code consist of six weight-2 $Z$ Paulis and two weight-6 $X$ Paulis. Every logical state is a simultaneous $+1$ eigenstate of all eight operators.}
    \label{tab:shor_stabilizer}
    \renewcommand{\arraystretch}{1.25}
    \begin{tabular}{||c|c|c|c|c|c|c|c|c|c||}
        \hline\hline
        & 1 & 2 & 3 & 4 & 5 & 6 & 7 & 8 & 9 \\
        \hline
        $S_1$ & $Z$ & $Z$ & $I$ & $I$ & $I$ & $I$ & $I$ & $I$ & $I$ \\
        $S_2$ & $I$ & $Z$ & $Z$ & $I$ & $I$ & $I$ & $I$ & $I$ & $I$ \\
        $S_3$ & $I$ & $I$ & $I$ & $Z$ & $Z$ & $I$ & $I$ & $I$ & $I$ \\
        $S_4$ & $I$ & $I$ & $I$ & $I$ & $Z$ & $Z$ & $I$ & $I$ & $I$ \\
        $S_5$ & $I$ & $I$ & $I$ & $I$ & $I$ & $I$ & $Z$ & $Z$ & $I$ \\
        $S_6$ & $I$ & $I$ & $I$ & $I$ & $I$ & $I$ & $I$ & $Z$ & $Z$ \\
        $S_7$ & $X$ & $X$ & $X$ & $X$ & $X$ & $X$ & $I$ & $I$ & $I$ \\
        $S_8$ & $I$ & $I$ & $I$ & $X$ & $X$ & $X$ & $X$ & $X$ & $X$ \\
        \hline\hline
    \end{tabular}
\end{table}

\subsection*{Syndrome With Commutation Relation}

Given a set of stabilizer generators, error detection relies directly on the commutation relation between the generators and Pauli errors. Error detection follows from the commutation relation between a stabilizer and an error. Consider a logical state $\vert{}\psi\rangle_L\in\mathcal{C}(\mathcal{S})$ and a Pauli error $E_k\in\mathcal{P}_n$. If $E_k$ anticommutes with a stabilizer generator $S_i$, then

\begin{equation}
    S_i\bigl(E_k|\psi\rangle\bigr)
    =
    -E_k\bigl(S_i|\psi\rangle\bigr)
    =
    -E_k|\psi\rangle ,
\end{equation}

so the corrupted state is still an eigenstate of $S_i$ with eigenvalue $-1$. Measuring all generators yields a syndrome bitstring $s=(s_1,\ldots,s_{n-k})$ with the mapping 

\begin{equation}
    s_i=
    \begin{cases}
    0 & \text{if }[S_i,E_k]=0,\\
    1 & \text{if }\{S_i,E_k\}=0,
    \end{cases}
\end{equation}

Here, we use the standard definitions for the commutator $[A,B]=AB-BA$ and the anticommutator $\{A,B\}=AB+BA$. The measured eigenvalue of $S_i$ is expressed as $(-1)^{s_i}$, where $s_i \in \{0,1\}$ is recorded as a syndrome bit. 

When $E_k$ commutes with every stabilizer generator, the syndrome is the all-zero string. However, a trivial syndrome does not guarantee the absence of errors. A set of Pauli errors can change the logical state while remaining completely undetectable by the syndrome. Such errors act as non-trivial logical operators.

\subsection*{Logical Operators and Distance}

A trivial syndrome does not mean that nothing has happened. Every $[[n,k,d]]$ code contains Pauli operators of the minimum weight $d$, the \emph{logical Pauli operators}, that commute with every stabilizer and therefore trigger no syndrome bit, yet map one logical state to another, thereby causing a logical error. For $k$ encoded qubits one may choose $k$ pairs $(X_L^j,Z_L^j)$ in $N(\mathcal{S})\setminus\mathcal{S}$ such that $X_L^j$ anticommutes with $Z_L^j$ and commutes with both $X_L^{j'}$ and $Z_L^{j'}$ for $j'\neq j$. Each pair then acts as logical Pauli $X$ and $Z$ on the $j$-th encoded qubit.

The distance of a stabilizer code is the minimum weight of the logical operators,

\begin{equation}
d=\min\bigl\{\,|L|\;\big|\; L\in N(\mathcal{S})\setminus\mathcal{S}\,\bigr\},
\label{eq:distance}
\end{equation}

where $N(\mathcal{S})$ denotes the set of all Pauli operators that commute with every element of $\mathcal{S}$. This means the distance is the minimum weight of a Pauli that commutes with every stabilizer yet lies outside $\mathcal{S}$.

Here are two examples of encoding a single logical qubit ($k=1$) using the repetition code and Shor's code, together with their code distances.

\begin{itemize}
    \item \textbf{Repetition code ($[[3,1,1]]$):} The logical operators are $X_L = X_1 X_2 X_3$ and $Z_L = Z_1$, equivalently $Z_2$ or $Z_3$. The $X$-type logical operator has weight $3$, so a single bit flip is always detected. A single phase-flip is not detected because $Z_1$ commutes with all stabilizer generators while acting non-trivially on the logical state, so it is an undetectable logical error. With $d_x$ and $d_z$ the minimum weights of the $X$- and $Z$-type logical operators, $d_x = 3$ and $d_z = 1$, hence $d = \min(d_x,d_z) = 1$. The code corrects one bit flip and no phase flip.

    \item \textbf{Shor's nine-qubit code ($[[9,1,3]]$):} For the logical basis states in Eqs.~\eqref{eq:shor0} and~\eqref{eq:shor1}, representative logical operators are $X_L = Z_1 Z_4 Z_7$ and $Z_L = X_1 X_2 X_3$. Every Pauli operator of weight $1$ or $2$ either anticommutes with some stabilizer, and is therefore detected, or is itself a stabilizer such as $Z_1Z_2$, and so acts trivially. No logical operator has weight below $3$, so $d=3$ and the code detects and corrects an arbitrary single-qubit error.
\end{itemize}

The Knill-Laflamme criterion can now be revisited in terms of weight. Let $t=\lfloor (d-1)/2 \rfloor$, so that $d \geq 2t+1$, and let $E_a$ and $E_b$ be Pauli errors of weight at most $t$. The product $E_a^\dagger E_b$ has weight at most $2t<d$, so it cannot be a nontrivial logical operator. It must either anticommute with some stabilizer or lie in $\mathcal{S}$. In the former case, the corresponding matrix element vanishes, while in the latter case, it acts trivially on the code space. In both cases Eq.~\eqref{eq:KL} holds, so every Pauli error of weight at most $t$ is correctable.

The generators define the code space via Eq.~\eqref{eq:log_state} and fix the distance via Eq.~\eqref{eq:distance}. What remains is the practical problem of measuring these parity checks without destroying the encoded information, known as \emph{syndrome extraction}.

\section{Syndrome Extraction}\label{sec:syndrome}

Implementing a stabilizer code on physical hardware requires syndrome extraction, the process of identifying errors so they can be corrected without disturbing the encoded information~\cite{terhal_quantum_2015,dennis_topological_2002}. Rather than measuring the stabilizer generators $S_1, \dots, S_{n-k}$ directly on the data qubits, their eigenvalues are mapped onto auxiliary (ancilla) qubits measured in the computational basis. These measurements project the physical state into a joint eigenspace of the stabilizer generators. Notably, because every generator commutes with all logical operators, the measurement reveals no information about the encoded logical state, leaving any of the logical states intact. The circuit executing this mapping is a \emph{syndrome extraction circuit}, representing the practical workhorse of quantum error correction experiments~\cite{krinner_realizing_2022,google_quantum_ai_suppressing_2023,google_quantum_ai_and_collaborators_quantum_2025,chao_quantum_2018,chao_flag_2020,chamberland_topological_2020}.

\subsection*{Why Not Measure Qubit by Qubit?}

Most quantum hardware provides native single-qubit readout in the computational ($Z$) basis, and in the $X$ basis by applying a Hadamard gate. What it does not provide is a native, non-destructive measurement of a joint Pauli operator, such as the generator $Z_1Z_2$ or $X_1X_2X_3X_4X_5X_6$ in Shor's code. Measuring each qubit separately and multiplying the outcomes classically is not appropriate because the individual measurements destroy the logical state. In the three-qubit repetition code, $Z_1$ is itself the logical operator $Z_L$, so measuring $Z_1$ and $Z_2$ one at a time reveals the encoded qubit and collapses $\alpha|000\rangle+\beta|111\rangle$ onto $|000\rangle$ or $|111\rangle$, even though the product of the two outcomes does equal the eigenvalue of $Z_1Z_2$. Syndrome extraction must therefore be designed to extract only the joint parity and nothing else, leaving states already in a definite eigenspace unchanged. That requirement shapes the design of \emph{Pauli product measurement} (PPM) circuits.

\subsection*{Pauli Product Measurement}

The standard method for extracting the syndrome is to couple the data qubits to a syndrome qubit that records the parity. What is needed is a circuit that maps the eigenvalue of a multi-qubit Pauli $P$ onto that auxiliary qubit without collapsing superpositions already contained in an eigenspace of $P$. 

\begin{figure}[htp]
    \centering
    \begin{tabular}{@{}c@{\hspace{0.1em}}c@{}}
        \includegraphics[width=0.5\textwidth]{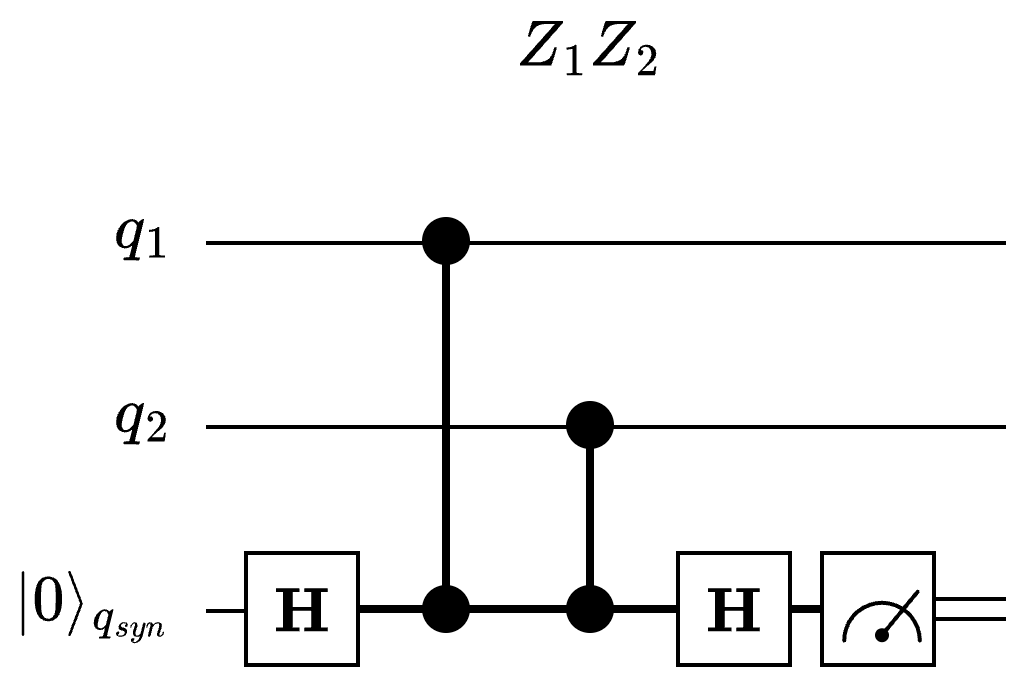} &
        \includegraphics[width=0.5\textwidth]{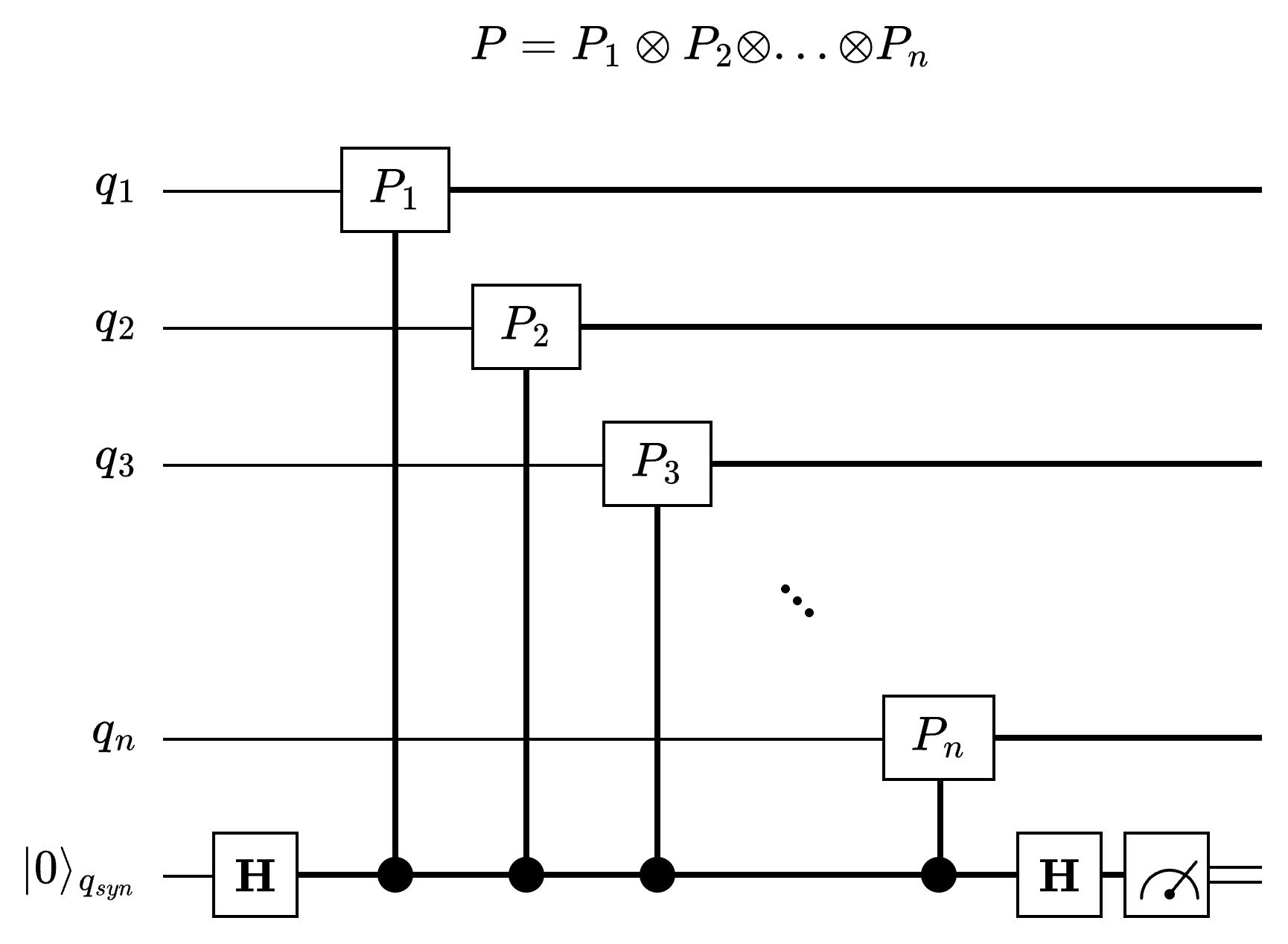} \\[0.35em]
        (a) & (b)
    \end{tabular}
    \caption{Parity-check measurement with a single ancilla. (a)~The circuit for $P=Z_1Z_2$. The syndrome qubit $q_{\mathrm{syn}}$ is initialized in $|0\rangle$, a Hadamard prepares $|+\rangle$, $\mathrm{CZ}$ gates with $q_1$ and $q_2$ write the parity onto its phase, and a second Hadamard followed by the measurement $M$ returns the $X$-basis eigenvalue. (b)~The same circuit pattern measures a general Pauli $P=P_1 \otimes P_2 \otimes P_3\cdots \otimes P_n$, with each controlled $P_k$ applied to the $k$-th data qubit as a target qubit from the syndrome qubit.}
    \label{fig:pauli_measure}
\end{figure}

The circuit in Fig.~\ref{fig:pauli_measure} (a) shows an example of the $Z_1Z_2$ parity check of the repetition code. The syndrome qubit is first prepared in $|+\rangle$ by a Hadamard gate. Two $\mathrm{CZ}$ gates then use phase kickback to write the joint $Z$ parity onto the phase of the syndrome qubit. A second Hadamard maps that phase back onto the computational basis, where a standard measurement reads it out.

If the data lie in the $+1$ eigenspace of $Z_1Z_2$, spanned by $|00\rangle$ and $|11\rangle$, the two CZs flip the syndrome qubit an even number of times, which cancel, and the measurement always returns $0$. However, if they lie in the $-1$ eigenspace instead, spanned by $|01\rangle$ and $|10\rangle$, the syndrome qubit gets a single phase flip, and the measurement returns $1$,

\begin{align}
    (\alpha|00\rangle+\beta|11\rangle)\otimes|0\rangle
    &\;\longrightarrow\;
    (\alpha|00\rangle+\beta|11\rangle)\otimes|0\rangle, \\
    (\alpha|01\rangle+\beta|10\rangle)\otimes|0\rangle
    &\;\longrightarrow\;
    (\alpha|01\rangle+\beta|10\rangle)\otimes|1\rangle.
\end{align}

Note the data state in either eigenspace is left unchanged, and only the parity is transferred onto the syndrome qubit.

Any multi-qubit Pauli can be measured similarly by using the circuit illustrated in Fig.~\ref{fig:pauli_measure} (b). We first prepare the syndrome qubit in $|+\rangle$, apply each controlled-$P_k$ gate with the syndrome qubit as control and the $k$-th data qubit as target, and measure in the $X$ basis. While the $+1$ outcome, obtaining $0$, projects the data qubits onto the $+1$ eigenspace of $P$, the $-1$ outcome, obtaining $1$, projects them onto the $-1$ eigenspace. Repeating the circuit for every stabilizer generator yields the full syndrome.

\subsection*{Discretizing Errors}

Because syndrome extraction reveals only error information without disturbing the encoded logical state, it satisfies the correctability criteria discussed in Section~\ref{sec:criterion}. In addition, it is important to note that the syndrome measurement process projects a general error onto a definite syndrome with corresponding Pauli errors, effectively discretizing the continuum error into Pauli ones. We start from the fact that any $n$-qubit operator can be rewritten as a Pauli expansion.

\begin{equation}
E = \sum_{P} c_P P ,
\end{equation}

\noindent where the sum runs over all $n$-qubit Pauli strings, and the coefficients $c_P$ are complex numbers. Consequently, when a logical state is exposed to a noisy environment, the state evolves into a superposition of corrupted states, each corresponding to a specific Pauli error $P$.

\begin{equation}
E\vert\psi\rangle_L = \sum_{P} c_P\, P\vert\psi\rangle_L .
\end{equation}

Each Pauli term $P$ carries a distinct syndrome $s(P)=(s_1,\ldots,s_{n-k})$, fixed by the commutation rule of Section~\ref{sec:stab},
\begin{equation}
s_i(P)=
\begin{cases}
0 & \text{if }[S_i,P]=0,\\
1 & \text{if }\{S_i,P\}=0.
\end{cases}
\end{equation}

During syndrome extraction, measuring the generators $\{S_1,\ldots,S_{n-k}\}$ effectively projects the state onto the corresponding syndrome,

\begin{equation}
\Pi_s = \prod_{i=1}^{n-k} \frac{I+(-1)^{s_i}S_i}{2}.
\end{equation}

Because distinct Pauli errors can yield the exact same syndrome $s$, measuring the syndrome acts as a projective operation on the corrupted state. Obtaining a specific outcome $s$ collapses any general noise process, preserving only those Pauli error terms whose commutation relations with the stabilizer generators match $s$. 

\begin{equation}
\Pi_s E\vert\psi\rangle_L
= \sum_{P:\,s(P)=s} c_P\, P\vert\psi\rangle_L .
\end{equation}

A logical state can always be prepared either by the ideal encoding circuit or by projecting onto the $+1$ eigenstates of the stabilizer generators. The physical data qubits are then exposed to a noisy environment, after which the stabilizer generators $\{S_i\}$ should be measured to extract a classical syndrome $s$. Because that measurement discretizes the continuous noise, the classical decoder therefore needs only to infer a set of Pauli corrections, both bit- and phase-flips, from $s$~\cite{google_quantum_ai_exponential_2021}. 

In practice, the error correction cycle is repeated over many syndrome measurement rounds, since the syndrome extraction circuits are themselves noisy, and the decoder works from the whole syndrome history rather than a single round~\cite{google_quantum_ai_and_collaborators_quantum_2025}. The correction is often tracked in software as a Pauli frame rather than applied to the qubits. The specifics of decoding and correction are addressed in later chapters. For the remainder of this chapter, we therefore stay with encoding and work through further QEC code constructions.

\section{CSS Code}\label{sec:css}

Many practical stabilizer codes are classified as Calderbank-Shor-Steane (CSS) type~\cite{calderbank_good_1996,steane_simple_1996,steane_multiple_1996}. The main feature of such codes is that their stabilizer generators are formed with purely $X$-type or purely $Z$-type, so bit- and phase-flip errors can be treated almost independently. The construction generalizes the concatenation idea behind Shor's code and sits at the center of modern quantum memory design.

A CSS code is built from two classical linear codes, with one containing the dual of the other. One supplies the $Z$ stabilizers that detect bit-flip errors through a parity-check matrix $H_Z$. The other supplies the $X$ stabilizers that detect phase-flip errors through $H_X$. Each row of these matrices is a stabilizer generator, with ones marking the qubits on which a nontrivial Pauli acts. One of simplest examples is the $[[4,2,2]]$ code with $H_X=H_Z=\begin{pmatrix}1&1&1&1\end{pmatrix}$, whose two weight-4 stabilizers are $X_1X_2X_3X_4$ and $Z_1Z_2Z_3Z_4$.

Formally, we represent these stabilizer generators as binary vectors over $\mathbb{F}_2 = \{0, 1\}$, where addition is performed modulo 2. The requirement that every $X$-type stabilizer commutes with every $Z$-type stabilizer then reduces to a single matrix condition, 

\begin{equation}
    H_X H_Z^T = 0 \pmod 2 ,
\end{equation}

\noindent where $H_X$ and $H_Z$ represent the parity-check matrices defining the $X$- and $Z$-stabilizer generators, respectively. This holds because an $X$-type check and a $Z$-type check commute if and only if they overlap on an even number of qubits.

As before, a CSS code is denoted by its parameters $[[n,k,d]]$, which are determined directly by the binary parity-check matrices $H_X$ and $H_Z$. To establish how $H_X$ and $H_Z$ fix these parameters, we rely on four linear-algebraic concepts listed in Table~\ref{tab:linear_algebra_concepts}. 

\begin{table}[htbp]
    \centering
    \caption{Core linear-algebraic concepts and notations over $\mathbb{F}_2$.}
    \label{tab:linear_algebra_concepts}
    \begin{tabular}{llp{7.5cm}}
    \hline
    \textbf{Name} & \textbf{Notation} & \textbf{Definition} \\
    \hline
    \hline
    Hamming weight & $|v|$ & Number of non-zero elements in $v \in \mathbb{F}_2^n$. \\
    Rank & $\mathrm{rank}(H)$ & Number of linearly independent rows in $H$. \\
    Kernel & $\ker(H)$ & $\{v \in \mathbb{F}_2^n : Hv = 0 \pmod 2\}$, vectors whose corresponding syndrome bits are all trivial. \\
    Row space & $\mathrm{row}(H)$ & All modulo-2 linear combinations of the rows of $H$. \\
    \hline
    \hline
    \end{tabular}
\end{table}

Let $n$ be the number of physical qubits, corresponding to the column dimension of $H_X$ and $H_Z$, which should always be the same. The total number of encoded logical qubits $k$ is then given by the total number of physical qubits minus the independent parity constraints, 

\begin{equation}
    k = n - \mathrm{rank}(H_X) - \mathrm{rank}(H_Z),
    \label{eq:k}
\end{equation}

\noindent and the overall code distance $d$ is defined as

\begin{equation}
    d = \min(d_X, d_Z),
    \label{eq:d}
\end{equation}

\noindent where $d_X$ and $d_Z$ are the minimum Hamming weights of vectors in $\ker(H_Z) \setminus \mathrm{row}(H_X)$ and $\ker(H_X) \setminus \mathrm{row}(H_Z)$, respectively. In other words, this is the minimum Pauli weight that commutes with all the given stabilizers but does not belong to the stabilizer group. Given the mathematical framework for specifying the QEC parameters, we can evaluate their validity and logical performance. Now let's explore some examples using this scheme.

\subsection*{The Shor's Code $[[9,1,3]]$}

Shor's $[[9,1,3]]$ code is one example of the CSS codes, as Table~\ref{tab:shor_stabilizer} shows: the $X$- and $Z$-type generators are the rows of the two binary parity-check matrices in Eq.~\eqref{eq:shor_css},

\begin{equation}
    \label{eq:shor_css}
    H_Z=
    \begin{pmatrix}
    1&1&0&0&0&0&0&0&0\\
    0&1&1&0&0&0&0&0&0\\
    0&0&0&1&1&0&0&0&0\\
    0&0&0&0&1&1&0&0&0\\
    0&0&0&0&0&0&1&1&0\\
    0&0&0&0&0&0&0&1&1
    \end{pmatrix},
    \qquad
    H_X=
    \begin{pmatrix}
    1&1&1&1&1&1&0&0&0\\
    0&0&0&1&1&1&1&1&1
    \end{pmatrix}.
\end{equation}

Its parity-check matrices contain two independent $X$-type generators ($\mathrm{rank}(H_X) = 2$) and six independent $Z$-type generators ($\mathrm{rank}(H_Z) = 6$). Applying Eqs.~\eqref{eq:k} and~\eqref{eq:d} yields $k = 9 - (2 + 6) = 1$ and $d = \min(3, 3) = 3$, confirming its notation as a $[[9,1,3]]$ CSS code.

An alternative example is the Steane code $[[7,1,3]]$~\cite{steane_simple_1996}, which reaches the same distance with two fewer qubits and is also a CSS code.

\subsection*{The Steane $[[7,1,3]]$ Code}

Both $H_X$ and $H_Z$ are taken from the classical $[7,4,3]$ code~\cite{steane_simple_1996,steane_multiple_1996,bombin_homological_2007}, which contains its dual and therefore satisfies the commutation relation. The resulting stabilizer matrices are

\begin{equation}
    \begin{aligned}
    H_X = H_Z= \begin{pmatrix}
        1&1&1&1&0&0&0 \\
        0&1&1&0&1&1&0 \\
        0&0&1&1&0&1&1
    \end{pmatrix}.
    \end{aligned}
\end{equation}

Equations~\eqref{eq:k} and~\eqref{eq:d} give $k=7-6=1$ and $d=3$. Relative to Shor's code the Steane code uses seven qubits instead of nine at the same distance, and its symmetry supports many advantages in implementing logical gates, which is why it appears so often in the fault-tolerance literature~\cite{rosenfeld_magic_2025,postler_demonstration_2022}.

So far we have been exploring certain CSS code examples. However, constructing scalable quantum memories requires structured code families whose parity-check matrices scale systematically, allowing logical error rates to be exponentially suppressed via systematically scaling the code distance. An interesting framework constructs such stabilizer matrices using bivariate polynomials defined over cyclic shift matrices, a recipe that unifies the Kitaev toric code, color codes, and gross codes as special instances. In the next section, we first establish this common scheme, apply it to check each code family, and subsequently return in Section~\ref{sec:graphics} to visually map their unit-cell geometries onto a torus.

\subsection*{Bivariate Bicycle Code}\label{sec:ring}

While the CSS examples in previous sections specified $H_X$ and $H_Z$ by listing every generator explicitly, here we illustrate QEC code families that define these matrices systematically using two key inputs, a pair of lattice dimensions $(\ell, m)$ and a pair of bivariate polynomials, $A$ and $B$, which define the connectivity pattern between the data and syndrome qubits for each parity check~\cite{yoder_tour_2025,bravyi_high-threshold_2024}.

For positive integers $\ell$ and $m$, let $I_\ell$ and $I_m$ denote the $\ell \times \ell$ and $m \times m$ identity matrices, respectively, and let $S_\ell$ and $S_m$ denote the corresponding \emph{cyclic shift matrices}. In particular, row $i$ of $S_\ell$ has a single $1$ in column $(i \bmod \ell) + 1$, and likewise row $j$ of $S_m$ has a single $1$ in column $(j \bmod m) + 1$. For instance,

\begin{equation}
    S_2 = \begin{pmatrix}
        0&1 \\
        1&0
        \end{pmatrix}, \ \
    S_3 = \begin{pmatrix}
        0&1&0 \\
        0&0&1 \\
        1&0&0
        \end{pmatrix}, \ \
    S_4 = \begin{pmatrix}
        0&1&0&0 \\
        0&0&1&0 \\
        0&0&0&1 \\
        1&0&0&0
        \end{pmatrix}, \cdots.
    \label{eq:s}
\end{equation}

The polynomials $A$ and $B$ are built from monomials in the matrix variables $x$ and $y$, defined via Kronecker products of two such matrices,

\begin{equation}
    x = S_\ell \otimes I_m ,
    \qquad
    y = I_\ell \otimes S_m ,
    \label{eq:xy}
\end{equation}

These matrix representations always commute with one another ($xy = yx$) and satisfy the periodic boundary conditions $x^\ell = y^m = I_{\ell m}$. Equivalently, the same construction can be expressed in terms of the quotient ring,

\begin{equation}
    R = \mathbb{F}_2[x,y,x^{-1},y^{-1}]\big/\bigl(x^\ell-1,\, y^m-1\bigr), 
    \label{eq:ring}
\end{equation}

\noindent which provides a compact representation of the periodic $\ell\times m$ lattice, where the constant term $x^0y^0=1$ corresponds to the identity matrix $I_{\ell m}$.

A CSS code family within this framework is specified by a pair of bivariate polynomials $A, B \in R$ having the following forms, 

\begin{equation}
    A = \sum_{i} x^{a_i} y^{b_i} \quad \text{and} \quad B = \sum_{j} x^{c_j} y^{d_j},
\end{equation}

where the exponent pairs $(a_i,b_i)$ and $(c_j,d_j)$ determine the stabilizer group of the code. The parity-check matrices $H_X, H_Z \in \mathbb{F}_2^{\ell m \times 2\ell m}$ are constructed as block matrices,
\begin{equation}
H_X = \bigl[ A \big| B \bigr] \quad \text{and} \quad H_Z = \bigl[ \overline{B} \big| \overline{A} \bigr] ,
\label{eq:HXHZ_ring}
\end{equation}

\noindent where $\overline{(\cdot)}$ denotes the linear mapping each monomial to its inverse, 

\begin{equation}
\overline{x^a y^b} \longmapsto x^{-a} y^{-b}.
\end{equation}

This map corresponds to matrix transposition. Consequently, for the block-structured parity-check matrices above, the CSS condition is automatically satisfied for any $A,B\in R$,

\begin{equation}
H_X H_Z^{T} = AB + BA = 0
\quad\text{(mod 2)}.
\end{equation}

Every choice of $A$ and $B$ therefore yields a valid CSS code. However, we still need to check whether the code is non-trivial, that is, whether the parameter choices encode $k>0$ logical qubits with code distance $d>1$. 

Using Eqs.~\eqref{eq:k} and~\eqref{eq:d} together with $\mathrm{rank}(H_X)=\mathrm{rank}(H_Z)$, the parameters become
\begin{equation}
n = 2\ell m \quad \text{and} \quad k = 2\,\dim\bigl(\ker(A)\cap\ker(B)\bigr) ,
\label{eq:nk_ring}
\end{equation}
while the distance is again the minimum weight of a nontrivial logical. Codes constructed in this manner are known as \emph{bivariate bicycle codes} (BB codes)~\cite{bravyi_high-threshold_2024}, reflecting the use of two polynomial variables ($x$ and $y$) as well as two block-circulant matrix blocks ($A$ and $B$).

Therefore, a range of code families within this construction is specified by the pair of bivariate polynomials $A, B \in R$ and the lattice dimensions $(\ell, m)$. Now we are ready to look at these examples, where we apply this framework to construct the parity-check matrices for three foundational code families: the Kitaev toric code, the color code, and gross code~\cite{yoder_tour_2025,bravyi_high-threshold_2024,liang_generalized_2025}.

\subsection*{The Kitaev Toric Code}\label{sec:toric}
The Kitaev toric code, also known as \emph{topological codes}, is the geometrically local special case of the BB codes~\cite{kitaev_fault-tolerant_2003,dennis_topological_2002,fowler_surface_2012,roffe_quantum_2019}. Choose the polynomials $A$ and $B$ as 

\begin{equation}
    A = 1 + x \quad \text{and} \quad B = 1 + y
    \label{eq:toric_poly}
\end{equation}

\noindent in the ring $R$ of Eq.~\eqref{eq:ring}. Each polynomial has two non-zero terms, so every stabilizer row from Eq.~\eqref{eq:HXHZ_ring} has weight four Pauli checks. Substituting the cyclic shift matrices of Eq.~\eqref{eq:xy} gives

\begin{equation}
    \begin{aligned}
    H_X &= \bigl[\, I + x \;\big|\; I + y \,\bigr]
    = \bigl[\, I_{\ell m} + S_\ell\otimes I_m \;\big|\; I_{\ell m} + I_\ell\otimes S_m \,\bigr] , \\
    H_Z &= \bigl[\, I + y^{-1} \;\big|\; I + x^{-1} \,\bigr]
    = \bigl[\, I_{\ell m} + I_\ell\otimes S_m^{m-1} \;\big|\; I_{\ell m} + S_\ell^{\ell-1}\otimes I_m \,\bigr] .
    \end{aligned}
\end{equation}

Evaluating Eq.~\eqref{eq:nk_ring} for this code family yields $k = 2$ logical qubits on $n = 2\ell m$ physical qubits. The code distance is determined directly by the lattice dimensions $\ell$ and $m$,

\begin{equation}
    d = \min(\ell,m).
\end{equation}

For a symmetric lattice with $\ell = m = L$, this construction yields the well-known family of Kitaev toric codes defined on an $L \times L$ periodic grid (torus). A graphical representation of this construction is shown and discussed in Section~\ref{sec:graphics}.

\begin{equation}
    [[n,k,d]] = [[2L^{2},\,2,\,L]] .
\end{equation}

The same local checks on an open lattice with boundaries, rather than a torus, give the \emph{surface code} used in memory experiments on current-generation quantum processors~\cite{krinner_realizing_2022,google_quantum_ai_suppressing_2023,google_quantum_ai_and_collaborators_quantum_2025}. Removing the periodic boundary conditions reduces the number of logical qubits from $k=2$ to $k=1$ and modifies the stabilizer generators at the boundaries. For a distance-$d$ surface-code patch, the resulting code has parameters $[[d^2,1,d]]$.

Any Pauli error of weight less than $d$ cannot cause a logical error and is therefore detectable. Consequently, the code can correct up to $t$ Pauli errors, where $t$ is given by Eq.~\eqref{eq:t}.

As a concrete check, take $L=3$. With the cyclic shift matrix $S_3$ of Eq.~\eqref{eq:s}, the stabilizer matrices of the toric code, $H_X$ and $H_Z$, become the $9\times 18$ arrays

\begin{equation}
    H_X=
    \left[
    \begin{array}{ccccccccc@{\quad}|@{\quad}ccccccccc}
    1&0&0&1&0&0&0&0&0&1&1&0&0&0&0&0&0&0\\
    0&1&0&0&1&0&0&0&0&0&1&1&0&0&0&0&0&0\\
    0&0&1&0&0&1&0&0&0&1&0&1&0&0&0&0&0&0\\
    0&0&0&1&0&0&1&0&0&0&0&0&1&1&0&0&0&0\\
    0&0&0&0&1&0&0&1&0&0&0&0&0&1&1&0&0&0\\
    0&0&0&0&0&1&0&0&1&0&0&0&1&0&1&0&0&0\\
    1&0&0&0&0&0&1&0&0&0&0&0&0&0&0&1&1&0\\
    0&1&0&0&0&0&0&1&0&0&0&0&0&0&0&0&1&1\\
    0&0&1&0&0&0&0&0&1&0&0&0&0&0&0&1&0&1
    \end{array}
    \right],
    \end{equation}
    \begin{equation}
    H_Z=
    \left[
    \begin{array}{ccccccccc@{\quad}|@{\quad}ccccccccc}
    1&0&1&0&0&0&0&0&0&1&0&0&0&0&0&1&0&0\\
    1&1&0&0&0&0&0&0&0&0&1&0&0&0&0&0&1&0\\
    0&1&1&0&0&0&0&0&0&0&0&1&0&0&0&0&0&1\\
    0&0&0&1&0&1&0&0&0&1&0&0&1&0&0&0&0&0\\
    0&0&0&1&1&0&0&0&0&0&1&0&0&1&0&0&0&0\\
    0&0&0&0&1&1&0&0&0&0&0&1&0&0&1&0&0&0\\
    0&0&0&0&0&0&1&0&1&0&0&0&1&0&0&1&0&0\\
    0&0&0&0&0&0&1&1&0&0&0&0&0&1&0&0&1&0\\
    0&0&0&0&0&0&0&1&1&0&0&0&0&0&1&0&0&1
    \end{array}
    \right],
\end{equation}

\noindent and the parameters are $[[18,2,3]]$.

Writing every entry by hand is fine at this size, but it quickly becomes impractical as $\ell$ and $m$ grow. A more scalable view is to treat $H_X$ and $H_Z$ as binary images, with each matrix element being visualized as a single pixel that is white for $0$ and black for $1$. 

\begin{figure}[htpb]
    \centering
    \begin{minipage}[t]{0.48\textwidth}
        \centering
        {\setlength{\fboxsep}{0pt}\setlength{\fboxrule}{0.4pt}\fbox{\includegraphics[width=\linewidth]{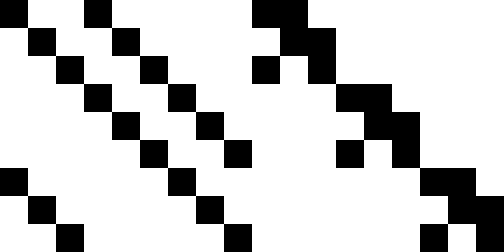}}}\\[0.3em]
        (a)~$H_X$
    \end{minipage}\hfill
    \begin{minipage}[t]{0.48\textwidth}
        \centering
        {\setlength{\fboxsep}{0pt}\setlength{\fboxrule}{0.4pt}\fbox{\includegraphics[width=\linewidth]{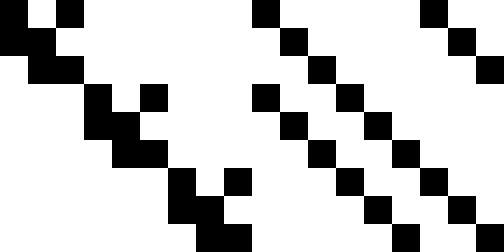}}}\\[0.3em]
        (b)~$H_Z$
    \end{minipage}
    \caption{Binary sparsity structure of the parity-check matrices $H_X$ and $H_Z$ for the $L=3$ Kitaev toric code ($[[18,2,3]]$). White pixels represent $0$ and black pixels represent $1$.}
    \label{fig:toric_HXHZ}
\end{figure}

Figure~\ref{fig:toric_HXHZ} shows the same $L=3$ arrays in that format. The picture makes several structural facts immediate. The matrices are sparse, with only four black pixels per row. The left and right halves of each image are from polynomials $A$ and $B$ following Eq.~\eqref{eq:HXHZ_ring}.

\subsection*{The Color Code}\label{sec:color}
The color code is another special case~\cite{steane_error_1996,bombin_topological_2006} by choosing the polynomials $A$ and $B$ as follows, 
\begin{equation}
A = 1 + x + xy \quad \text{and} \quad B = 1 + y + xy
\label{eq:color_poly}
\end{equation}
in the ring $R$ of Eq.~\eqref{eq:ring}. Each polynomial has three non-zero elements, so every stabilizer row has weight six Pauli checks. Again, substituting the cyclic shift matrices of Eq.~\eqref{eq:xy} gives
\begin{equation}
\begin{aligned}
H_X &= \bigl[\, I + x + xy \;\big|\; I + y + xy \,\bigr] , \\
H_Z &= \bigl[\, I + y^{-1} + x^{-1}y^{-1} \;\big|\; I + x^{-1} + x^{-1}y^{-1} \,\bigr] .
\end{aligned}
\end{equation}

Whenever $\ell$ and $m$ are both multiples of three, Eq.~\eqref{eq:nk_ring} yields $k=4$ logical qubits on $n=2\ell m$ physical qubits. Otherwise $k=0$. When $\ell=m=L$ with $L$ a positive multiple of three one obtains
\begin{equation}
[[n,k,d]] = [[2L^{2},\,4,\,4L/3]] ,
\end{equation}
including the smallest examples $[[18,4,4]]$ with $L=3$ and $[[72,4,8]]$ with $L=6$~\cite{deCarvalho2021flat}. 

\begin{figure}[htpb]
    \centering
    \begin{minipage}[t]{0.48\textwidth}
        \centering
        {\setlength{\fboxsep}{0pt}\setlength{\fboxrule}{0.4pt}\fbox{\includegraphics[width=\linewidth]{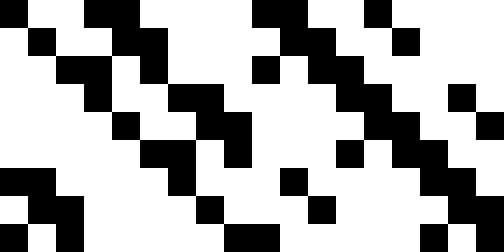}}}\\[0.3em]
        (a)~$H_X$
    \end{minipage}\hfill
    \begin{minipage}[t]{0.48\textwidth}
        \centering
        {\setlength{\fboxsep}{0pt}\setlength{\fboxrule}{0.4pt}\fbox{\includegraphics[width=\linewidth]{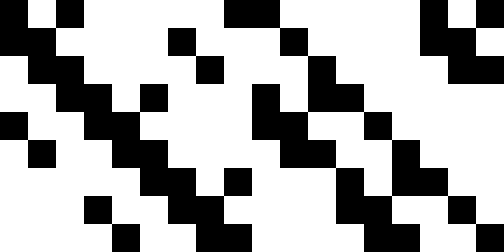}}}\\[0.3em]
        (b)~$H_Z$
    \end{minipage}
    \caption{Binary sparsity structure of the parity-check matrices $H_X$ and $H_Z$ for the $L=3$ color toric code ($[[18,4,4]]$). White pixels represent $0$ and black pixels represent $1$.}
    \label{fig:color_HXHZ}
\end{figure}

Figure~\ref{fig:color_HXHZ} shows the $9\times 18$ matrices for $L=3$ in the same binary image as the toric example, where each row has weight six.

Relative to the Kitaev code, increasing the check weight can yield additional logical qubits and a higher encoding rate. This motivates qLDPC codes, which are QEC codes with parity checks of bounded weight. In particular, we are interested in constructions that achieve a higher encoding rate ($r = k/n$), the ratio of the number of logical qubits to the number of data qubits, while maintaining the check weight as six.

\subsection*{The Gross code}\label{sec:gross}

The gross code family is notable for its high encoding rate, encoding relatively more logical qubits per physical qubit than other examples~\cite{yoder_tour_2025,bravyi_high-threshold_2024}. Defined on an $\ell \times m$ torus with dimensions $\ell = 6(r + b)$ and $m = 6r$ for $r \in \mathbb{Z}$ and $b \in \{0, 1\}$, this code family is specified by the exponent vector $(a, b, c, d) = (-1, -3, 3, -1)$, corresponding to the polynomials

\begin{equation}
\ell = 6(r + b),\quad m = 6r,
\qquad
A = 1 + x + x^{-1}y^{-3} ,
\qquad
B = 1 + y + x^{3}y^{-1} ,
\label{eq:gross}
\end{equation}

Alternatively, the same polynomials can be expressed in an equivalent form by multiplying by overall monomials, which merely relabel physical qubits,
\begin{equation}
A = y^{-3} + x + x^{2}  \quad \text{and} \quad 
B = x^{3} + y + y^{2}.
\end{equation}

Each polynomial has weight three non-zero elements since there are three monomial terms, so every stabilizer row from Eq.~\eqref{eq:HXHZ_ring} has weight six Pauli checks. Equation~\eqref{eq:nk_ring} together with the distance formula in Eq.~\eqref{eq:d} yields the parameters $[[144,12,12]]$ when we set $r=1$ and $b=1$, encoding twelve logical qubits in $144$ data qubits at distance $12$. 

\begin{figure}[htpb]
    \centering
    \begin{minipage}[t]{0.48\textwidth}
        \centering
        {\setlength{\fboxsep}{0pt}\setlength{\fboxrule}{0.4pt}\fbox{\includegraphics[width=\linewidth]{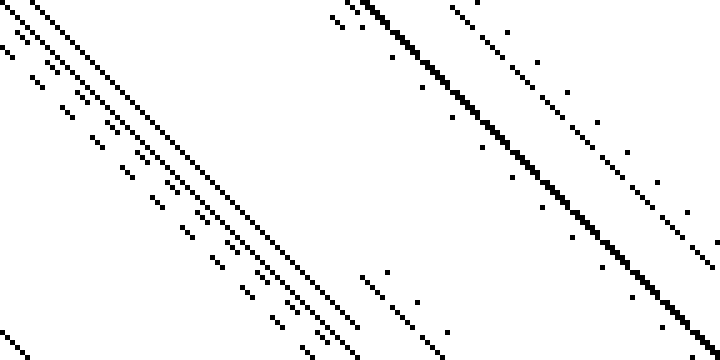}}}\\[0.3em]
        (a)~$H_X$
    \end{minipage}\hfill
    \begin{minipage}[t]{0.48\textwidth}
        \centering
        {\setlength{\fboxsep}{0pt}\setlength{\fboxrule}{0.4pt}\fbox{\includegraphics[width=\linewidth]{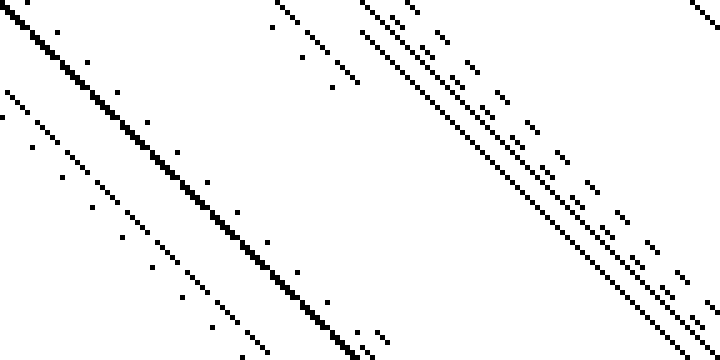}}}\\[0.3em]
        (b)~$H_Z$
    \end{minipage}
    \caption{Binary sparsity structure of the parity-check matrices $H_X$ and $H_Z$ for the gross code ($[[144,12,12]]$). White pixels represent $0$ and black pixels represent $1$.}
    \label{fig:gross_HXHZ}
\end{figure}

For the $n = 144$ instance ($\ell = 12, m = 6$), the parity-check matrices $H_X, H_Z \in \mathbb{F}_2^{72 \times 144}$ are illustrated as binary sparsity maps in Fig.~\ref{fig:gross_HXHZ}. Doubling the lattice dimension $m$ from $6$ to $12$ ($\ell = 12, m = 12$) under the same check polynomials produces the $[[288, 12, 18]]$ gross code. Crucially, this scaling code preserves the $k = 12$ logical qubits while increasing the code distance from $d = 12$ to $d = 18$.

\subsection*{Generalized Toric Codes}\label{sec:bb}

One interesting subclass of BB codes is the family of \emph{generalized toric codes}, which provides a unified formulation of weight-6 CSS codes, including color codes and gross codes~\cite{liang_generalized_2025,kim_time_dynamic_2026}. Their polynomials are defined as

\begin{equation}
    A = 1 + x + x^{a}y^{b} \quad \text{and} \quad B = 1 + y + x^{c}y^{d},
    \label{eq:gtc_poly}
\end{equation}

parameterized by the four integers $(a,b,c,d)$, the fixed terms $1+x$ and $1+y$ represent the local Pauli checks formed from nearest-neighboring data qubits around a syndrome qubit, as in the Kitaev toric code, while the monomials $x^{a}y^{b}$ and $x^{c}y^{d}$ specify additional non-local connections~\cite{liang_generalized_2025}. Further details on the local connectivities of the toric code and other codes are discussed in Section~\ref{sec:graphics}. Within this framework, the color code of Eq.~\eqref{eq:color_poly} corresponds to the instance $(a,b,c,d)=(1,1,1,1)$, while the gross code of Eq.~\eqref{eq:gross} corresponds to $(a,b,c,d)=(-1,-3,3,-1)$ on an $(\ell,m)=(12,6)$ lattice.

Table~\ref{tab:ring_codes} summarizes how these constructions fit within the common framework. Moving from local binomials and trinomials to longer-range BB polynomials increases the encoding rate while maintaining a comparable code distance. For example, the gross code encodes twelve logical qubits at distance $12$ using only $144$ data qubits, whereas an equivalent surface-code memory would require nearly $1700$~\cite{bravyi_high-threshold_2024,bravyi_tradeoffs_2010}. This corresponds to encoding rates of $12/144=1/12$ for the gross code and approximately $12/1700\approx 1/142$ for the surface code, representing roughly an order-of-magnitude improvement in encoding rate.

Syndrome extraction circuits for these BB codes are designed using the standard PPM circuit framework outlined in Sections~\ref{sec:syndrome} and~\ref{sec:css}, for both types of stabilizers. As the decoding performance of these codes, specifically toric codes, will be discussed in greater detail in subsequent chapters, the following section focuses exclusively on their graphical representations, known as \emph{Tanner graphs}.

\begin{table}[htpb]
    \centering
    \caption{Kitaev toric, color, and gross codes as instances of the bivariate bicycle codes. All share the stabilizer matrix structure of Eq.~\eqref{eq:HXHZ_ring}. They differ in the polynomials $A,B$ and the code sizes $(\ell,m)$.}
    \label{tab:ring_codes}
    \renewcommand{\arraystretch}{1.25}
    \begin{tabular}{||c|c|c|c|c||}
        \hline\hline
        \textbf{Code} & $\boldsymbol{(\ell,m)}$ & $\boldsymbol{A}$ & $\boldsymbol{B}$ & $\boldsymbol{[[n,k,d]]}$ \\
        \hline
        Toric & $(L,L)$ & $1+x$ & $1+y$ & $[[2L^{2},\,2,\,L]]$ \\
        \hline
        Color & $(L,L)$ & $1+x+xy$ & $1+y+xy$ & $[[2L^{2},\,4,\,4L/3]]$ \\
        \hline
        gross & $(12,6)$ & $1 + x+x^{-1}y^{-3}$ & $1 + y + x^{3}y^{-1}$ & $[[144,12,12]]$ \\
        \hline
        Two-gross & $(12,12)$ & $1 + x+x^{-1}y^{-3}$ & $1 + y + x^{3}y^{-1}$ & $[[288,12,18]]$ \\
        \hline\hline
    \end{tabular}
\end{table}

\section{Toric Layout}\label{sec:graphics}

The framework for generalized toric codes in Section~\ref{sec:ring} determines $H_X$ and $H_Z$ systematically via a fixed pair of bivariate polynomials. Additionally, these parity-check matrices can be visualized by defining a tripartite Tanner graph whose vertices are partitioned into three distinct sets, namely $X$-check operators (pink squares), data qubits (circles), and $Z$-check operators (green squares). For any CSS code, including BB codes, this graph is formed such that an edge indicates a non-trivial Pauli action ($X$ or $Z$) on a given data qubit, corresponding directly to the non-zero elements in the rows of the stabilizer generator matrices $H_X$ and $H_Z$.

In this Section, we begin by constructing the Tanner graphs for classical repetition codes and Shor's 9-qubit code, two foundational examples where a CSS code can be visualized as a simple tripartite graph. On top of this approach, we generalize the graphical construction to the BB codes. 

\subsection*{Tanner Graph}

\begin{figure}[htpb]
    \centering
    \begin{tabular}{@{}c@{\hspace{0.6em}}c@{}}
        \includegraphics[width=0.475\textwidth]{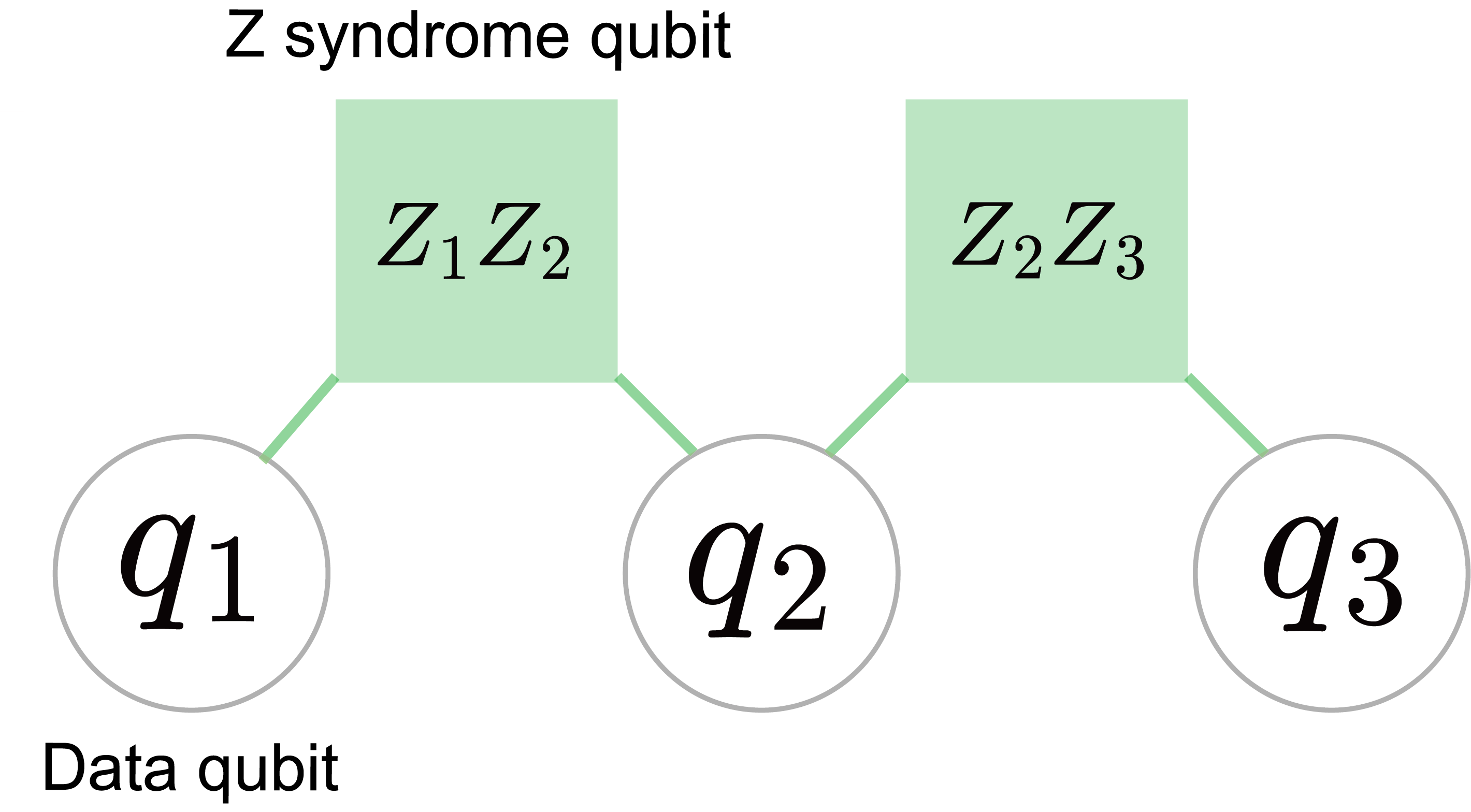} &
        \includegraphics[width=0.475\textwidth]{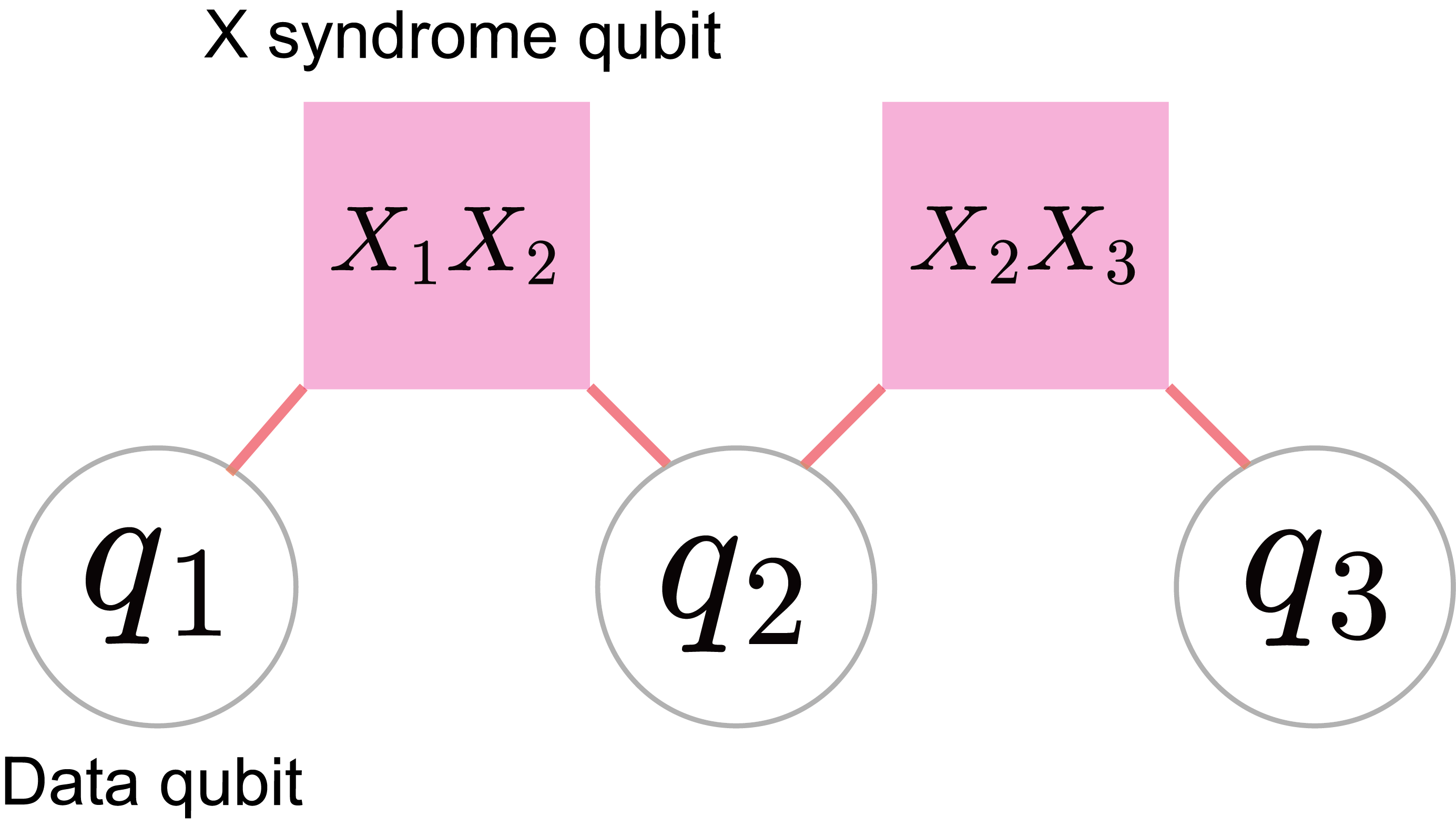} \\[0.35em]
        (a) & (b)
    \end{tabular}
    \caption{Tanner graphs of (a) the three-qubit repetition code and (b) its dual code, with the stabilizer generators corresponding to those discussed in Section~\ref {sec:rep}.}
    \label{fig:rep_checks}
\end{figure}

Each stabilizer generator corresponds to the support of a non-trivial Pauli operator acting on the data qubits. We therefore represent the stabilizer generators geometrically. Throughout this section, circles represent data qubits, while green and pink squares represent $Z$- and $X$-type stabilizer generators, respectively. Figure~\ref{fig:rep_checks}(a) and (b) illustrate this representation for the three-qubit repetition code and its dual code, introduced in Section~\ref{sec:rep}.

\begin{figure}[htpb]
    \centering
    \includegraphics[width=0.75\linewidth]{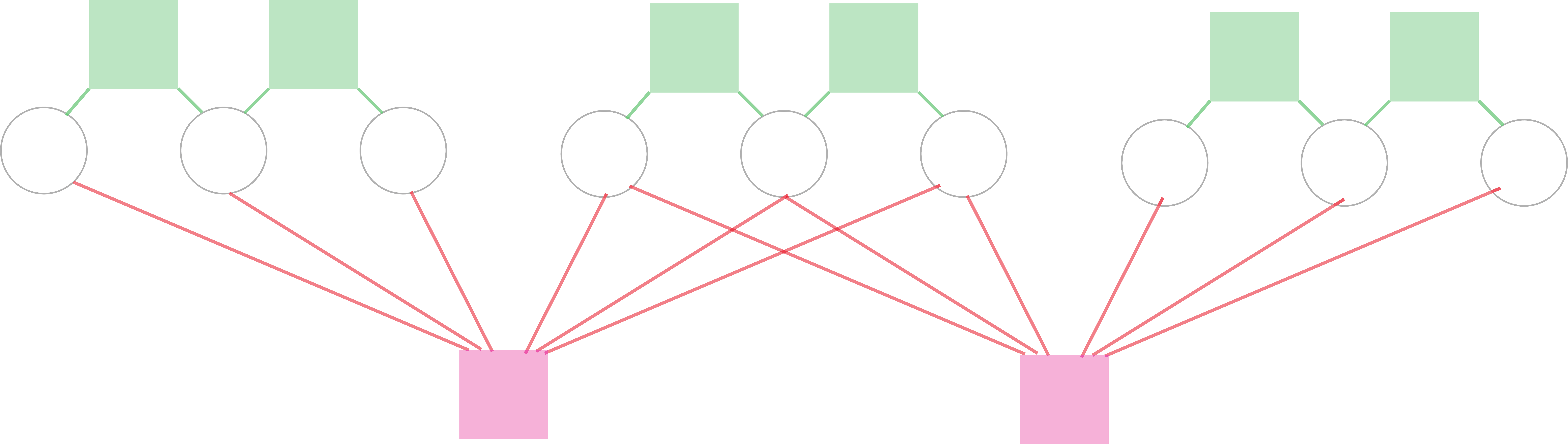}
    \caption{Tanner graph of Shor’s $[[9,1,3]]$ code, with the stabilizer generators corresponding to those listed in Table~\ref{tab:shor_stabilizer}.}
    \label{fig:shor_checks}
\end{figure}

Shor’s $[[9,1,3]]$ code extends this Tanner-graph construction by incorporating both $X$- and $Z$-type stabilizer generators within a single code, as illustrated in Fig.~\ref{fig:shor_checks}. The nine data qubits are partitioned into three three-qubit repetition blocks and arranged on the central layer. The upper layer consists of six weight-2 $Z$-checks, each acting locally on a pair of data qubits within a single block, whereas the lower layer comprises two weight-6 $X$-checks that couple data qubits across adjacent blocks.

\subsection*{Unit Cell}

It is important to note that the full Tanner graphs of some QLDPC codes can quickly become visually dense. We therefore exploit the spatial periodicity of such codes to represent the connectivity between syndrome and data qubits compactly. The Tanner graph of a BB code can be represented on the periodic two-dimensional lattice $\mathbb{Z}_\ell\times\mathbb{Z}_m$, which we refer to as the \emph{toric layout}~\cite{yoder_tour_2025}. 

\begin{itemize}
    \item $L$ data qubit corresponding to the second column block of both $H_X$ and $H_Z$, acted on by $B$ in $H_X$ and by $\overline{A}$ in $H_Z$.
    \item $R$ data qubit corresponding to the first column block of both $H_X$ and $H_Z$, acted on by $A$ in $H_X$ and by $\overline{B}$ in $H_Z$.
    \item $X$ syndrome qubit whose support is a row of $H_X=\bigl[A\,\big|\,B\bigr]$,
    \item $Z$ syndrome qubit whose support is a row of $H_Z=\bigl[\overline{B}\,\big|\,\overline{A}\bigr]$.
\end{itemize}

\begin{figure}[htpb]
    \centering
    \includegraphics[width=0.8\linewidth]{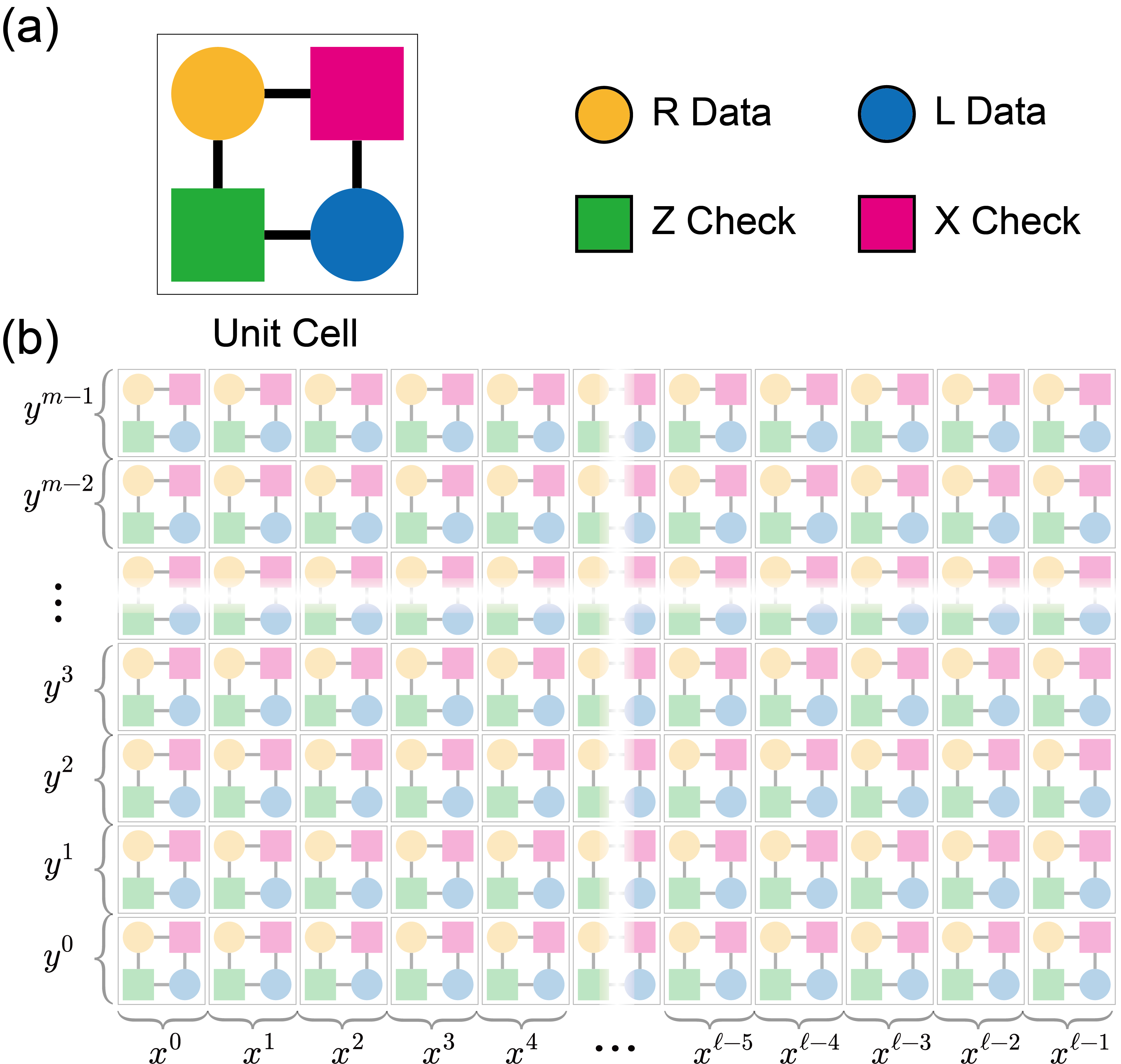}
    \caption{Unit cell of a toric layout for BB codes. The $2\times 2$ unit cell contains two data qubits, one $L$ and one $R$, and two syndrome qubits, one $X$ and one $Z$.}
    \label{fig:unit_cell_generic}
\end{figure}

As illustrated in Fig.~\ref{fig:unit_cell_generic}, we use a unit cell located at coordinates $(u,v)$, with $0\le u<\ell$ and $0\le v<m$. Each unit cell contains four vertices, $L$, $R$, $X$, and $Z$. Here, $L$ and $R$ represent the two types of data qubits, while $X$ and $Z$ represent the corresponding syndrome qubits.

We now visualize each monomial term of the polynomials $A$ and $B$ as an edge of the Tanner graph from a syndrome qubit to an $L$ or $R$ data qubit, which will be discussed through BB code examples. 

\subsection*{Tanner Graph: The Toric Code}

\begin{figure}[htpb]
    \centering
    \includegraphics[width=0.65\linewidth]{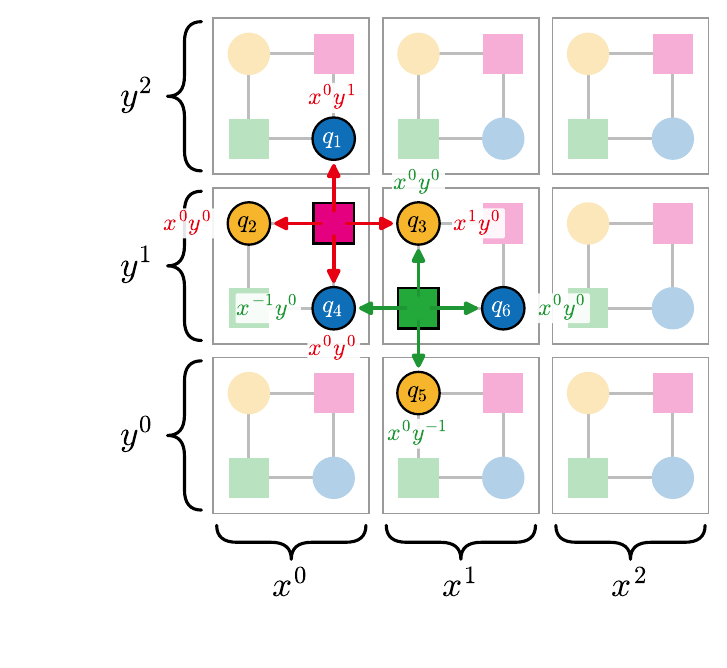}
    \caption{Toric layout of the toric code on an $L=3$ torus ($[[18,2,3]]$). Each $2\times2$ tile corresponds to the unit cell shown in Fig.~\ref{fig:unit_cell_generic}. Arrows indicate interactions between a highlighted $X$-check (pink) or $Z$-check (green) and the data qubits that form its stabilizer, each labeled by the corresponding polynomial term; all other qubits and checks are faded.}
    \label{fig:toric_unit}
\end{figure}

The toric code introduced in Section~\ref{sec:toric} is defined by the polynomials $A=1+x$ and $B=1+y$. Figure~\ref{fig:toric_unit} tiles this unit cell across an $L=3$ torus ($\ell=m=3$), illustrating the complete Tanner graph of the $[[18,2,3]]$ code, as discussed in Section~\ref{sec:toric}. Every $X$-check and $Z$-check node connects locally to four nearest-neighbor data qubits, two $L$-type data qubits and two $R$-type data qubits. The relative location of each connected data qubit with respect to a syndrome qubit is determined directly by the corresponding monomial in the polynomial. 

In particular, a monomial $x^a y^b$ specifies a displacement $(a,b)$ between cell coordinates on the torus, where the exponent of $x$ determines the displacement along the horizontal direction and the exponent of $y$ determines the displacement along the vertical direction, with all coordinates interpreted modulo $(\ell,m)$. For example, $A=1+x$ specifies two horizontal connections between a syndrome qubit and data qubits. The constant term $1=x^0y^0$ connects a syndrome qubit to the corresponding data-qubit type in the same unit cell, while the term $x=x^1y^0$ connects it to the same data qubit type in the neighboring unit cell displaced by one step in the horizontal direction. Similarly, $B=1+y$ specifies two vertical connections: the constant term $1$ gives the corresponding data qubit in the same unit cell, while the term $y$ connects the syndrome qubit to the corresponding data qubit type in the neighboring unit cell displaced by one step in the vertical direction. Thus, for each stabilizer type, the polynomials $A$ and $B$ determine which $L$ or $R$ data-qubit vertices are connected to the $X$- and $Z$-type syndrome qubits, as well as the relative cell in which each connected data qubit is located. Note that every stabilizer of toric codes interacts locally with nearest-neighbor data qubits.

\subsection*{Tanner Graph: The Color Code}

\begin{figure}[htpb]
    \centering
    \includegraphics[width=0.85\linewidth]{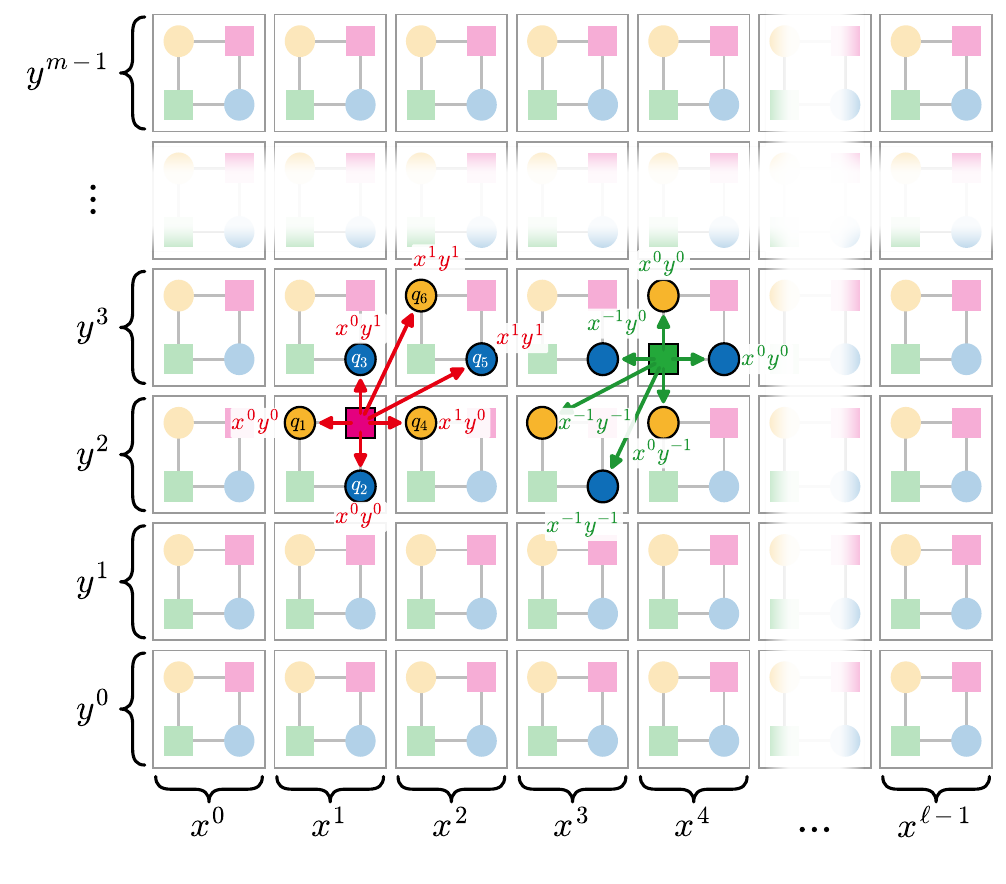}
    \caption{Toric layout of the color code. A $Z$-check and an $X$-check, each of weight six, are shown with the longer-range edges defined by the polynomials in Eq.~\eqref{eq:color_poly}, each edge labeled by its polynomial term; all other qubits and checks are faded. Note that each $X$- and $Z$-stabilizer acts on the same set of data qubits.}
    \label{fig:color_unit}
\end{figure}

The color code introduced in Section~\ref{sec:color} is obtained by setting the polynomials to $A=1+x+xy$ and $B=1+y+xy$. Each stabilizer generator has weight six, of these six connections, four extend to data qubits in neighboring unit cells through the local $1+x$ and $1+y$ terms, similarly to those in the toric codes, while the remaining two correspond to long-range connections across the $\ell\times m$ torus. Following the same approach as the toric code, Fig.~\ref{fig:color_unit} shows the corresponding Tanner graph of the $[[2L^{2},4,4L/3]]$ code for $L$ a multiple of three. The figure illustrates both an $X$-type and a $Z$-type stabilizer check, together with the corresponding polynomial terms associated with each edge. In this construction, both stabilizer generators are connected to the same six data qubits, which is a topological feature of the color code family.

\subsection*{Tanner Graph: The Gross Code}

\begin{figure}[htpb]
    \centering
    \includegraphics[width=0.85\linewidth]{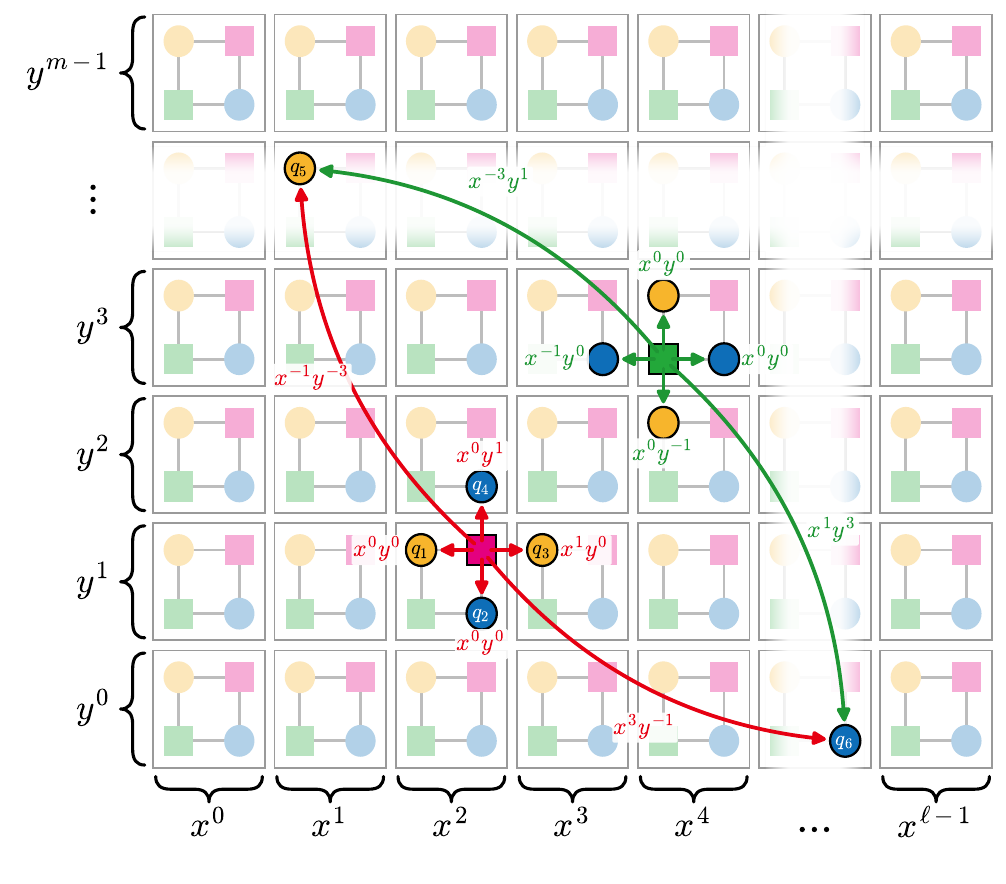}
    \caption{Toric layout of the Gross code $[[144,12,12]]$ on an $(\ell,m)=(12,6)$ torus. A representative $Z$-check and $X$-check, each of weight six, are shown with the longer-range edges (curved) defined by polynomials in Eq.~\eqref{eq:gross}, each edge labeled by its polynomial term; all other qubits and checks are faded.}
    \label{fig:bb_unit}
\end{figure}

For the gross code, we set the polynomials according to Eq.~\eqref{eq:gross}. Figure~\ref{fig:bb_unit} illustrates these connections between a syndrome qubit and its supporting data qubits, together with the full $12\times6$ toric layout that realizes the $[[144,12,12]]$ gross code. 

\subsection*{Tanner Graph To Decoder}

A decoder is a classical algorithm that uses the measured syndrome to infer which Pauli error most likely occurred. While a simple lookup table provides a straightforward decoding strategy, it quickly becomes impractical for large codes, as an $[[n,k,d]]$ stabilizer code has $n-k$ independent syndrome bits and therefore up to $2^{n-k}$ possible syndromes. Hence, the decoder may need to exploit the structure of the target CSS code to determine which correction operator is most likely to restore the encoded state.

The structure of a CSS code can be visualized using its Tanner graph, whose vertices and edges represent the data qubits and stabilizer generators and their connectivity, as we discussed so far. For the Kitaev toric code shown in Fig.~\ref{fig:toric_unit}, a chain of Pauli errors produces an even number of non-trivial syndrome bits, with the affected syndrome bits appearing at the endpoints of the error chain. These endpoints can therefore be paired by finding minimum-weight paths between them, leading to the minimum-weight perfect matching (MWPM) decoder commonly used for such codes~\cite{dennis_topological_2002,fowler_surface_2012}. For other families of BB codes, message-passing methods on the Tanner graph, such as belief propagation (BP), provide an alternative decoding approach that naturally exploits the sparse graph structure~\cite{panteleev_degenerate_2021,roffe_decoding_2020}. 

However, these approaches generally rely on an explicitly constructed structure of the code and its own error mechanisms. As QEC schemes become increasingly diverse and incorporate non-local connectivity and more complex noise processes, designing an efficient decoder analytically can become increasingly challenging. This motivates neural-network-based decoders, which instead learn the mapping from measured syndromes to likely correction operators directly from simulated and experimental data~\cite{bausch_learning_2024,google_quantum_ai_and_collaborators_quantum_2025}. Such approaches can provide a more flexible decoding framework and potentially adapt to complex code structures and noise models where conventional, structure-specific decoders become difficult to design while achieving promising accuracy. 

\section{Conclusion}\label{sec:conclusion}

Achieving a reliable quantum memory begins with the conceptual idea of \emph{redundancy}, which is distributing quantum information across many physical components so that it can be protected against errors. Section~\ref{sec:properties} showed why this idea cannot be applied directly from classical to quantum systems. Three fundamental obstacles arise: (1) an unknown quantum state cannot be cloned, (2) direct measurement generally disturbs or collapses the quantum state, and (3) physical noise can involve a continuum of errors. In this chapter, we have seen how quantum error correction overcomes these obstacles through a sequence of key ideas. (1) Entanglement allows the logical state to be distributed across many physical qubits, thereby introducing redundancy without cloning the state. (2, 3) Pauli-product measurements reveal only error parities without directly measuring the encoded information, while the resulting syndrome projects the effects of continuous physical noise onto a discrete set of Pauli errors.

The three-qubit repetition code of Section~\ref{sec:rep} makes this error-detection and correction mechanism explicit for bit-flip errors through the syndrome. Shor's $[[9,1,3]]$ code of Section~\ref{sec:shor} extends this idea to arbitrary single-qubit Pauli errors. Building on these examples, the Knill--Laflamme conditions in Section~\ref{sec:criterion} establish the general conditions under which errors can be corrected. We then introduced the stabilizer formalism in Section~\ref{sec:stab}, in which quantum codes are defined through commuting multi-qubit Pauli operators called stabilizers. Section~\ref{sec:syndrome} showed how the eigenvalues of these stabilizers can be measured through syndrome extraction circuits without directly measuring the encoded quantum information.

Scalable quantum memories require systematic code constructions that suppress logical errors as the code size increases. The Calderbank-Shor-Steane (CSS) construction~\cite{calderbank_good_1996,steane_simple_1996} provides such a framework by combining the stabilizer formalism with a pair of parity-check matrices, $H_X$ and $H_Z$, representing $X$ and $Z$ stabilizers. In Section~\ref{sec:ring}, we introduced the bivariate bicycle (BB) code framework as one promising family of CSS codes. This framework includes several important examples, such as the Kitaev toric code~\cite{kitaev_fault-tolerant_2003}, the color code~\cite{bombin_topological_2006}, and the gross code~\cite{bravyi_high-threshold_2024,yoder_tour_2025}. These constructions illustrate the potential of quantum low-density parity-check (qLDPC) codes to realize compact quantum memories with relatively high encoding rates $k/n$~\cite{gottesman_fault-tolerant_2014}.

The final stage of the QEC process is decoding, in which the decoder finds the most likely error from the measured syndrome and recovers the logical codespace with an appropriate correction. This problem can often be reinterpreted as a graph problem through the Tanner graph, as discussed in Section~\ref{sec:graphics}, by employing a graphical representation through the toric layouts. Different decoding strategies can be applied to CSS codes to improve their logical performance, including minimum-weight perfect matching (MWPM) and belief-propagation (BP) decoders. Neural-network decoders offer a complementary and more general approach~\cite{bausch_learning_2024,google_quantum_ai_and_collaborators_quantum_2025}. In addition to relying on their graphical structure, they can learn a nonlinear mapping from measured syndromes to likely corrections while accommodating more realistic noise models and incorporating additional analog information from the physical devices. Such flexibility becomes increasingly important as QEC moves from idealized theoretical models toward experimental systems with complex and correlated noise mechanisms~\cite{mcewen_removing_2021,mcewen_resolving_2022}. The remainder of this book develops this perspective in greater detail, building on the conceptual foundation established in this chapter.

\bibliographystyle{spmpsci-unsrt}
\bibliography{reference}

\end{document}